\documentclass[11pt]{article}
\newif\ifpackingcompact
\ifdefined\PackingSimpleEdition\packingcompactfalse\else\packingcompacttrue\fi
\usepackage[letterpaper,margin=1in]{geometry}
\usepackage[T1]{fontenc}
\usepackage{lmodern,microtype,amsmath,amssymb,amsthm,mathtools,aliascnt}
\usepackage[dvipsnames]{xcolor}
\usepackage{enumitem,graphicx,booktabs,tabularx,array,framed}
\setlist[itemize,enumerate]{itemsep=1pt, topsep=4pt, parsep=0pt}

\usepackage{tikz}
\usepackage{todonotes}
\usetikzlibrary{arrows.meta,positioning,calc,fit,backgrounds}
\AtBeginDocument{\DeclareFontShape{T1}{lmr}{bx}{sc}{<->ssub*lmr/m/sc}{}}
\usepackage{xr-hyper}
\usepackage{hyperref}
\usepackage{cleveref}
\usepackage{xcolor}

\usepackage[most]{tcolorbox}

\definecolor{softblue}{RGB}{245,249,255}
\definecolor{algframe}{RGB}{185,202,224}
\definecolor{deepblue}{RGB}{25,55,110}

\definecolor{citationteal}{RGB}{57,112,116}
\hypersetup{colorlinks=true,citecolor=citationteal,linkcolor=black,urlcolor=citationteal,hypertexnames=false,
 pdfauthor={Madhumita Kundu, Fahad Panolan, Saket Saurabh, Meirav Zehavi}}
\newtheorem{theorem}{Theorem}[section]

\newaliascnt{lemma}{theorem}
\newtheorem{lemma}[lemma]{Lemma}
\aliascntresetthe{lemma}
\newaliascnt{proposition}{theorem}

\aliascntresetthe{proposition}
\newaliascnt{corollary}{theorem}
\newtheorem{corollary}[corollary]{Corollary}
\aliascntresetthe{corollary}
\newaliascnt{claim}{theorem}

\aliascntresetthe{claim}
\newaliascnt{observation}{theorem}

\aliascntresetthe{observation}
\theoremstyle{definition}
\newaliascnt{definition}{theorem}

\aliascntresetthe{definition}
\newaliascnt{remark}{theorem}

\aliascntresetthe{remark}
\crefname{lemma}{Lemma}{Lemmas}
\crefname{theorem}{Theorem}{Theorems}
\crefname{proposition}{Proposition}{Propositions}
\crefname{corollary}{Corollary}{Corollaries}
\crefname{claim}{Claim}{Claims}
\crefname{observation}{Observation}{Observations}
\crefname{definition}{Definition}{Definitions}
\crefname{remark}{Remark}{Remarks}

\newcommand{\Oh}{\mathcal{O}}

\newcommand{\eps}{\varepsilon}

\setlist{itemsep=3pt,topsep=5pt,leftmargin=2em}
\tikzset{
 proofbox/.style={draw,rounded corners=2pt,align=center,inner sep=7pt,font=\small},
 proofarrow/.style={-{Stealth[length=2mm]},line width=.55pt},
 vertex/.style={circle,draw,inner sep=0pt,minimum size=5.5mm,font=\small},
 prooflabel/.style={font=\small,align=center}}

\usepackage{caption}
\usepackage{etoolbox}
\AtBeginEnvironment{definition}{\color{black}}

\usepackage{needspace,longtable}
\newcolumntype{Y}{>{\raggedright\arraybackslash}X}
\newcolumntype{P}[1]{>{\raggedright\arraybackslash}p{#1}}
\newaliascnt{assumption}{theorem}

\aliascntresetthe{assumption}
\crefname{assumption}{Assumption}{Assumptions}
\IfFileExists{thmtools.sty}{\usepackage{thmtools,thm-restate}}{}

\newcommand{\et}{\eta}

\allowdisplaybreaks[1]

\definecolor{overviewheading}{RGB}{0,0,0}

\newif\ifpaperhascitations
\AddToHook{cmd/cite/before}{\global\paperhascitationstrue}
\AddToHook{cmd/nocite/before}{\global\paperhascitationstrue}

\newcommand{\afterethseriesobjective}{%
  \par\medskip
  \begingroup\small\noindent
  \textbf{Aim of the series.}
  The main aim of the \emph{After ETH} series is qualitative.
  For the algorithmic results, we ask which problems admit subexponential
  algorithms under the stated SAT assumptions. Our quantitative focus is on
  VC/FVS and $d$-\textsc{Hitting Set}, where we track how a given SAT
  speedup improves the exponent in the running time as a function of the
  parameter.
  \par\endgroup\medskip}
\AddToHook{cmd/maketitle/after}{\afterethseriesobjective}

\input{after-eth-boxes}

\usepackage{comment}
\renewcommand{\afterethseriesobjective}{}
\newcommand{\lam}{\lambda}
\newcommand{\MC}{{\sc Max $k$-Coverage}}

\DeclareRobustCommand{\resultref}[1]{{\hypersetup{linkcolor=blue}\ref{#1}}}

\newcommand{\quantSAT}{the Quantitative $d$-{\sc SAT} Assumption}
\newcommand{\packingtime}{\ifpackingcompact T\else S_d\fi}
\newcommand{\edgepackingtime}{\ifpackingcompact T\else S_3\fi}
\newcommand{\patternpackingtime}{\ifpackingcompact T\else S_h\fi}

\title{After ETH: Canonical Sparsification for Set Packing and Covering}
\hypersetup{pdftitle={After ETH: Canonical Sparsification for Set Packing and Covering}}
\author{%
Madhumita Kundu\thanks{Ben-Gurion University of the Negev, Be'er Sheva, Israel. Email: \texttt{madhumit@post.bgu.ac.il}, \texttt{meiravze@bgu.ac.il}.}
\and
Fahad Panolan\thanks{School of Computer Science, University of Leeds, Leeds, UK. Email: \texttt{F.Panolan@leeds.ac.uk}.}
\and
Saket Saurabh\thanks{Institute of Mathematical Sciences, HBNI, Chennai and Homi Bhabha National Institute, Mumbai, India. \texttt{saket@imsc.res.in}. The work has been supported by the Anusandhan National Research Foundation (ANRF), Government of India, through the J. C. Bose Grant (ANRF/JBG/2026/000288/MS), European Research Council (ERC) Starting Grant (No. 101039913) and Israel Science Foundation (ISF) individual research grant (No. 1470/24).}
\and
Meirav Zehavi\footnotemark[1]
}

\date{} 

\begin{document}
\pagenumbering{roman}
\maketitle
\begin{abstract}
{\sc $d$-Hitting Set} and {\sc $d$-Set Packing} ask complementary questions about a family of sets of size at most $d$. The first asks for at most $k$ elements that meet every set, and the second asks for $k$ sets that are pairwise disjoint. Kundu et al.\ used a known sparsification theorem for {\sc $d$-Hitting Set} to obtain a subexponential algorithm under a quantitative assumption on SAT. This naturally leads to the following question. If {\sc 3-SAT} admits a subexponential algorithm in the number of variables, does {\sc $d$-Set Packing} admit a subexponential algorithm in the target packing size $k$ for every fixed $d$?

We answer this question affirmatively by proving a sparsification theorem for {\sc $d$-Set Packing}. For every fixed $d$ and $\rho>0$, we give a deterministic algorithm that, in time $2^{\rho k}|I|^{\Oh_d(1)}$, enumerates subfamilies of the input, each containing at most $C_{d,\rho}k$ sets. The input admits a $k$-packing if and only if one of these subfamilies does. Encoding each subfamily as a 3-CNF formula with $\Oh_{d,\rho}(k)$ variables then gives a subexponential algorithm in $k$ whenever {\sc 3-SAT} admits a subexponential algorithm in the number of variables.

Under the Quantitative $d$-{\sc SAT} Assumption, we obtain deterministic algorithms for {\sc $d$-Set Packing}, {\sc $d$-Set Cover}, and \MC\ on sets of size at most $d$, each with running time
\ifpackingcompact $2^{\Oh_d(k(\log\log k)^4/\sqrt{\log k})}|I|^{\Oh_d(1)}$\else $2^{\Oh_d(k(\log\log k)^{1-1/d}/(\log k)^{1/(2d)})}|I|^{\Oh_d(1)}$\fi.
For every fixed $0<\eps<1$, we also obtain a $(1-\eps)$-approximation for packing with nonnegative set weights and for coverage with nonnegative element weights. For integer weights in a fixed range, both algorithms are exact. The same bounds hold with the universe size in place of $k$.

Finally, we combine packing sparsification with a replacement argument that preserves prescribed matching endpoints. Under the same quantitative assumption, we obtain a deterministic algorithm for {\sc Edge Dominating Set} (equivalently, {\sc Minimum Maximal Matching}) on general graphs. For edge budget $k$, its running time is
\ifpackingcompact $2^{\Oh(k(\log\log k)^4/\sqrt{\log k})}|G|^{\Oh(1)}$\else $2^{\Oh(k(\log\log k)^{2/3}/(\log k)^{1/6})}n^{\Oh(1)}$\fi, where $n$ is the number of vertices in the input graph. 
\end{abstract}
\clearpage
\setcounter{tocdepth}{2}
\tableofcontents
\clearpage
\pagenumbering{arabic}

\section{Introduction}\label{sec:intro}
Let $\mathcal A$ be a family of sets over an $n$-element universe $U$.
In {\sc $d$-Set Packing}, each set has size at most $d$, and we ask whether $\mathcal A$ contains $k$ pairwise disjoint members.
Such a subfamily is called a \emph{$k$-packing}.
In {\sc $d$-Set Cover}, we ask whether at most $k$ members of $\mathcal A$ cover $U$.
The two questions coincide in a familiar special case.
If every set has size $d$ and $n=dk$, then $k$ disjoint sets cover $U$, and any cover by at most $k$ sets must consist of $k$ disjoint sets.
Even in this case, a solution uses only $k$ of as many as $\binom{dk}{d}$ candidate sets.

The complexity of packing has been studied both in the solution size $k$ and in the universe size $n$.
For packing $k$ triples, Bj\"orklund, Husfeldt, Kaski, and Koivisto~\cite{Packing-BHKK} 
gave a randomized algorithm running in time $\Oh^\ast(1.493^{3k})$, where $\Oh^\ast$ suppresses polynomial factors in the input length.
For every fixed $d$, Goyal, Misra, Panolan, and Zehavi~\cite{Packing-GMPZ} used representative families to obtain deterministic algorithms running in $2^{\Oh_d(k)}|I|^{\Oh(1)}$ time, including for weighted packing.
Koivisto~\cite{Packing-Koivisto} studied the case in which the chosen sets must also cover $U$. For fixed $d$, his algorithm counts the ways to partition $U$ into exactly $k$ pairwise disjoint input sets of size at most $d$ in time $\Oh^\ast((2-\delta_d)^n)$ for some $\delta_d>0$.

What would a subexponential algorithm in $k$ imply? Each triangle of a graph gives a triple of vertices, so an algorithm for {\sc 3-Set Packing} also finds vertex-disjoint triangles. Bj\"orklund et al.~\cite{Packing-BHKK} 
showed that a $2^{o(k)}|G|^{\Oh(1)}$-time algorithm for packing $k$ triangles would give a $2^{o(N)}|\Phi|^{\Oh(1)}$-time algorithm for {\sc 3-SAT} on $N$ variables. Recent work by OpenAI~\cite{OpenAI-ETH} and Claude (Anthropic)~\cite{sat} reports deterministic subexponential algorithms for fixed-width satisfiability. This leads us to ask whether the implication also goes in the other direction.

\begin{afterethhighlight}{The converse question}
If {\sc 3-SAT} on $N$ variables admits a deterministic $2^{o(N)}|\Phi|^{\Oh(1)}$-time algorithm, can we find $k$ pairwise disjoint input sets in deterministic time $2^{o(k)}|I|^{\Oh_d(1)}$ for every fixed maximum set size $d$?
\end{afterethhighlight}

For comparison, in {\sc $d$-Hitting Set} we seek at most $k$ elements that meet every input set. Kundu, Panolan, Saurabh, Xue, and Zehavi~\cite{Packing-XA1} 
answered the corresponding question affirmatively for every fixed $d\ge2$. They also obtained an explicit rate under the Quantitative $d$-{\sc SAT} Assumption~\cite[Assumption~4.2]{Packing-XA1}. For a fixed clause width $w$, its variable bound for a formula $\Phi$ on $N$ occurring variables is $2^{\Oh_w(N\log\log N/\sqrt{\log N})}|\Phi|^{\Oh(1)}$. We state the full assumption, including its dependence on the clause count, in Section~1.3. Under this assumption, their deterministic running time for {\sc $d$-Hitting Set} is~\cite{Packing-XA1}
\[
  2^{\Oh_d\!\left(k(\log\log k)^2/\sqrt{\log k}\right)}|I|^{\Oh(1)}.
\]

Why does the known kernel for packing leave a difficulty? Abu-Khzam~\cite{Packing-AbuKhzam} bounds the number of universe elements by $\Oh_d(k^{d-1})$, and the classical kernel bounds the number of candidate sets by $\Oh_d(k^d)$~\cite{Packing-DM}. 
The direct SAT encoding uses one selection variable for each candidate. Even on a universe of $3k$ elements, the input can contain $\binom{3k}{3}=\Theta(k^3)$ distinct triples. A SAT running time subexponential in the number of these variables need not be subexponential in $k$. Moreover, for fixed $d\ge3$ and $\gamma>0$, Dell and Marx~\cite{Packing-DM} rule out a polynomial-time kernel with $\Oh(k^{d-\gamma})$ sets unless $\mathrm{coNP}\subseteq\mathrm{NP}/\mathrm{poly}$.

We therefore allow several output families. For any fixed $\rho>0$, we spend $2^{\rho k}|I|^{\Oh_d(1)}$ time enumerating subfamilies, each with only $\Oh_{d,\rho}(k)$ candidates. If the input has a $k$-packing, one of these subfamilies contains all $k$ of its sets. We can then apply the SAT algorithm to the smaller families.

\subsection{A sparsification theorem for Set Packing}

Our first result is a sparsification theorem for {\sc $d$-Set Packing}. For {\sc $d$-Hitting Set}, Kundu et al.~\cite{Packing-XA1}
adapt the sparsification lemma of Lokshtanov, Saurabh, and Xue~\cite{hs}. For fixed $d$ and fixed sparsification parameter, this yields instances with only linearly many sets in the budget $k$. In {\sc Hitting Set}, each input set is a constraint that the solution must meet. In {\sc Set Packing}, the input sets are the candidates from which we choose the solution. Our algorithm enumerates small subfamilies of the original candidates. If the input admits a $k$-packing, some output subfamily contains all $k$ sets of such a packing.

The integer $s$ controls the tradeoff between enumeration time and family size. Increasing $s$ allows more candidates in each family and, for sufficiently large $s$, reduces the exponent in the enumeration time.


\begin{theorem}[Sparsification for Set Packing]
\label{thm:main-structural}
Let $d\geq 1$ be a fixed integer. There is a deterministic
algorithm that, given a {\normalfont\sc $d$-Set Packing} instance
$I=(\mathcal{A},k)$ and an integer $2\leq s\leq k$,
runs in time
\[
    2^{\Oh_d((k/s)\log s)}|I|^{\Oh_d(1)}
\]
and outputs a collection $\mathfrak{F}$ of subfamilies
of $\mathcal{A}$ satisfying the following properties.
\begin{enumerate}[label=\textup{(\roman*)}]
    \item For every $\mathcal{F}\in\mathfrak{F}$,
    $|\mathcal{F}|\leq 6^dks^{d-1}$.

    \item The input family $\mathcal{A}$ contains a $k$-packing
    if and only if some output family $\mathcal{F}\in\mathfrak{F}$
    contains a $k$-packing.
\end{enumerate}
If the input sets have nonnegative rational weights and a $k$-packing exists,
some output family contains a maximum-weight $k$-packing of the input family.
\end{theorem}

Theorem~\resultref{thm:main-structural} is unconditional. To obtain linear size for fixed $\rho>0$, let $a_d$ be a constant bounding the exponent in the enumeration time by $a_d(k/s)\log s$. Choose an integer $s\ge2$ with $a_d(\log s)/s\le\rho$. For $k\ge s$, the theorem then gives at most $C_{d,\rho}k$ sets per family in time $2^{\rho k}|I|^{\Oh_d(1)}$, with $C_{d,\rho}\coloneqq 6^d s^{d-1}$. For $k<s$, the exact algorithm in Section~\ref{sec:canonical} finds a $k$-packing of maximum weight whenever a $k$-packing exists, within the same bound up to a constant depending on $d$ and $\rho$. When $s$ depends on $k$, we use the time and size bounds of the theorem directly.

Since a packing of nonempty sets on an $n$-element universe has at most $n$ members, Theorem~\resultref{thm:main-structural} also gives subfamilies of at most $C_{d,\rho}n$ sets in time $2^{\rho n}|I|^{\Oh_d(1)}$.
Theorem~\resultref{thm:universe-sparsification} gives a direct construction by enumerating the possible unions of small packings.

\subsection{How a canonical packing survives}
Fix a total order on the input sets. We compare two $k$-packings lexicographically by listing their members in increasing order. Suppose a $k$-packing exists, and let $P$ be the lexicographically smallest one. We call $P$ the \emph{canonical packing}.
The proof of Theorem~\resultref{thm:main-structural} shows that some output family contains all of $P$. The algorithm constructs these families without knowing $P$.
\par\smallskip\noindent\textbf{Which small packings do we retain?} For the parameter $s$ in Theorem~\resultref{thm:main-structural}, let $r\coloneqq\lfloor k/s\rfloor$ and consider any $r$ members of $P$, forming a subpacking $Q$.
Then $Q$ is the lexicographically smallest $r$-packing with union $\bigcup Q$. Indeed, any smaller $r$-packing with the same union would still be disjoint from every set in $P\setminus Q$. 
Replacing $Q$ by that packing would give a lexicographically smaller $k$-packing, contradicting the choice of $P$.

We use this observation to construct a list $\mathcal L$ containing every $r$-subpacking of $P$.
For the bound in terms of the universe size $n$, we enumerate all subsets of the universe of size at most $dr$. For each such subset, we keep the lexicographically smallest $r$-packing with exactly that union, if one exists.
For the bound in terms of $k$, let $Y\coloneqq\bigcup(P\setminus Q)$. Since $P\setminus Q$ consists of $k-r$ sets, $|Y|\le d(k-r)$.
The packing $Q$ is also the lexicographically smallest $r$-packing avoiding $Y$, since a smaller one could replace $Q$ in $P$.
Using the representative-family algorithm of Fomin, Lokshtanov, Panolan, and Saurabh~\cite{Packing-FLPS}, we retain the lexicographically smallest $r$-packing avoiding $Y$ for every choice of at most $d(k-r)$ excluded elements for which such a packing exists.
The resulting list has at most $\binom{dk}{dr}$ entries and contains every $r$-subpacking of the same $P$.

\medskip

\noindent\textbf{How do we retain all of $P$ in one small family?} Each entry of $\mathcal L$ is a subfamily of $r$ input sets. A member of $P$ may appear in very few entries of the full list. We therefore count occurrences among entries that contain a prescribed subfamily $Z$.
Let $D\ge2$ be an integer with $|\mathcal L|\le D^r$.
For each proper subfamily $Z$ of an entry, including $Z=\emptyset$, let $\mathcal L_Z\coloneqq\{Q'\in\mathcal L:Z\subseteq Q'\}$. We output the input sets that occur in at least a $1/D$ fraction of the entries in $\mathcal L_Z$.
This output contains at most $rD$ sets, since the entries of $\mathcal L_Z$ contain $r|\mathcal L_Z|$ occurrences in total.
\par To see why one output contains all of $P$, start with $Z=\emptyset$. If some $A\in P$ occurs in fewer than a $1/D$ fraction of the entries in $\mathcal L_Z$, then $|\mathcal L_{Z\cup\{A\}}|<|\mathcal L_Z|/D$. We continue with $Z\cup\{A\}$.
Each step adds a new member of $P$, since every member already in $Z$ occurs in every remaining entry. After $r$ steps, fewer than $|\mathcal L|/D^r\le1$ entries would remain. Yet $Z$ would then be an $r$-subpacking of $P$ and hence itself an entry of $\mathcal L_Z$.
The process therefore stops with $|Z|<r$ and every member of $P$ meeting the threshold. This $Z$ extends to an $r$-subpacking of $P$ on our list, so the algorithm considers $Z$ and outputs a family containing all of $P$.
For weighted sets, we take $P$ to be the lexicographically smallest maximum-weight $k$-packing and use the same tie-breaking rule among maximum-weight $r$-packings. Section~\ref{sec:canonical} gives the full proof. 


\subsection{Algorithmic consequences}

Suppose that {\sc 3-SAT} admits a deterministic subexponential algorithm. Fix the maximum set size $d$ and any $\delta>0$. With $\rho=\delta/2$, Theorem~\resultref{thm:main-structural} enumerates the sparse subinstances in time $2^{\delta k/2}|I|^{\Oh_d(1)}$. Each subinstance has an equivalent 3-CNF with $\Oh_{d,\delta}(k)$ variables and clauses and can therefore be solved in time $2^{o(k)}|I|^{\Oh_d(1)}$. Solving all the subinstances gives a deterministic $2^{\delta k}|I|^{\Oh_d(1)}$-time algorithm for {\sc $d$-Set Packing}.

Drawing on the SAT algorithms of OpenAI~\cite{OpenAI-ETH} and Claude (Anthropic)~\cite{sat}, Kundu et al.~\cite[Assumption~4.2]{Packing-XA1} formulated the Quantitative $d$-{\sc SAT} Assumption. We use their formulation below. The stated decision bound follows from the exact-counting algorithm of Claude~\cite[Theorem~1]{sat} by testing whether the count is positive. We write $w$ for the clause width and $d$ for the maximum set size. For $x\ge0$, let $\lam(x)\coloneqq\log_2(x+2)$ and $\et(x)\coloneqq\log_2\log_2(x+4)$.

\begin{afterethhypothesis}{Quantitative $w$-{\sc SAT} Assumption}
A single deterministic algorithm decides satisfiability of every CNF formula $\Phi$ of width at most $w$ with $N$ occurring variables and $M$ distinct clauses in time
\[
  2^{\Oh\left(\min\left\{\frac{w^2N\et(N)}{\sqrt{\lam(N)}},
                          \frac{wM}{\sqrt{\lam(M)}}\right\}\right)}
  |\Phi|^{\Oh(1)}.
\]
The constants are independent of $w$.
\end{afterethhypothesis}

\ifpackingcompact We give two SAT encodings for each sparse instance of {\sc $d$-Set Packing}. \fi The direct encoding uses one selection bit per candidate set and asks whether exactly $k$ sets can be selected so that they are pairwise disjoint.\ifpackingcompact\ The second encoding describes the $k$ selected sets by short addresses and yields the faster running time.\fi
\ifpackingcompact

\begin{theorem}\label{thm:intro-packing}
Under \quantSAT, for every fixed $d\ge2$, each algorithm finds a $k$-packing or reports that none exists. The deterministic running times, up to a factor of $|I|^{\Oh_d(1)}$, are
\begin{center}
\normalfont
\begin{tabular}{@{}c@{\qquad\qquad}c@{}}
Linear-size 3-CNF & Short addresses \\[3pt]
$\displaystyle 2^{\Oh_d\!\left(\frac{k\et(k)^{1-1/d}}{\lam(k)^{1/(2d)}}\right)}$ &
$\displaystyle 2^{\Oh_d\!\left(\frac{k\et(k)^4}{\sqrt{\lam(k)}}\right)}$ \\
\end{tabular}
\end{center}
\end{theorem}

Let $S_d(k)\coloneqq k\et(k)^{1-1/d}/\lam(k)^{1/(2d)}$ and $T(k)\coloneqq k\et(k)^4/\sqrt{\lam(k)}$. For every fixed $d\ge2$, $T(k)=o(S_d(k))$. We use the short-address bound in Table~\ref{tab:main}.
\else
\begin{theorem}\label{thm:intro-packing}
Under \quantSAT, for every fixed $d\ge2$, the linear-size 3-CNF algorithm finds a $k$-packing or reports that none exists in deterministic time $2^{\Oh_d(S_d(k))}|I|^{\Oh_d(1)}$, where $S_d(k)\coloneqq k\et(k)^{1-1/d}/\lam(k)^{1/(2d)}$.
\end{theorem}
\fi

\paragraph{Covering and weighted objectives.}

Covering allows the chosen sets to overlap. To apply the packing algorithm, we assign each covered element to the first chosen set containing it. The resulting nonempty pieces are pairwise disjoint and have the same union as the chosen sets. They belong to the \emph{downward closure} of the input family, which contains every nonempty subset of each input set. Conversely, a packing of at most $k$ pieces gives a cover of their union by at most $k$ input sets, since we can replace each piece by an input set containing it. Each input set contributes at most $2^d-1$ pieces. Thus the maximum number of elements covered by at most $k$ input sets equals the maximum union size of a packing of at most $k$ pieces. In particular, a cover of the universe by at most $k$ input sets exists exactly when this maximum equals $n$.\par For the two weighted problems in Table~\ref{tab:main}, sparsification preserves an optimum. Rounding the weights yields the $(1-\eps)$-approximation for nonnegative rational weights.

\begin{theorem}\label{thm:main-algorithmic}
Under \quantSAT, for every fixed $d\ge1$ and $0<\eps<1$, the guarantees in Table~\ref{tab:main} hold deterministically.
Each running time includes a factor polynomial in the full input length, with exponent depending only on $d$ and, for approximation, on $\eps$.
The same guarantees hold with the universe size $n$ in place of $k$.
For the two weighted problems, exact optimization is possible in the same form of running time when the weights are integers in $\{0,\ldots,W\}$ for a fixed $W$, with dependence on $W$ in place of $\eps$.
\end{theorem}

\begin{table}[htbp]
\centering
\small
\begin{tabularx}{\linewidth}{@{}>{\raggedright\arraybackslash}p{0.44\linewidth}>{\raggedright\arraybackslash}X@{}}
\toprule
Problem & Guarantee in $2^{\Oh_{d,\eps}(\packingtime(k))}$ time \\
\midrule
{\sc $d$-Set Packing} & Find $k$ disjoint sets, if they exist \\
{\sc Max $k$-Coverage} & Maximize the number of elements covered by $k$ sets \\
{\sc $d$-Set Cover} & Find a cover of size at most $k$, if one exists \\
Maximum-weight {\sc $d$-Set Packing} & Obtain a $(1-\eps)$-approximation with at most $k$ sets \\
Element-weighted {\sc Max $k$-Coverage} & Obtain a $(1-\eps)$-approximation with at most $k$ sets \\
\bottomrule
\end{tabularx}
\caption{Every input set has size at most $d$. Both $d$ and the accuracy $\eps$ are fixed. Polynomial factors in the input length are suppressed. Packing uses set weights and coverage uses element weights. All weights are nonnegative binary rationals.}
\label{tab:main}
\end{table}

\subsection{Edge Dominating Set}
An \emph{edge dominating set} of a graph $G$ is a set $D\subseteq E(G)$ such that every edge outside $D$ shares an endpoint with an edge of $D$. In 1980, Yannakakis and Gavril~\cite{Packing-YG} showed that every edge dominating set can be transformed in polynomial time into a maximal matching of at most the same size. Since every maximal matching is an edge dominating set, the two minimum sizes coincide. They also proved that deciding whether this minimum is at most $k$ is NP-complete even on bipartite graphs of maximum degree three.

Exact algorithms for {\sc Edge Dominating Set} have been studied both in the number $n$ of vertices and in the edge budget $k$. For $n$-vertex graphs, van Rooij and Bodlaender~\cite{Packing-vRB12} combined enumeration of minimal vertex covers with branching to obtain an $\Oh(1.3226^n)$-time algorithm. Xiao and Nagamochi~\cite{Packing-XN14} improved this bound to $\Oh^\ast(1.3160^n)$. For the edge budget, Xiao, Kloks, and Poon~\cite{Packing-XKP13} gave an $\Oh^\ast(2.3147^k)$-time algorithm and a kernel with $\Oh(k^2)$ vertices and $\Oh(k^3)$ edges. Iwaide and Nagamochi~\cite{Packing-IN16} improved the running time to $\Oh^\ast(2.2351^k)$ using polynomial space.

The matching formulation brings packing and covering together. We seek at most $k$ pairwise disjoint edges whose endpoints cover every edge of $G$. Even when we discard an edge as a candidate for the matching, the matching must still cover at least one of its endpoints. Our construction uses the fact that replacing part of a matching by another matching on exactly the same endpoints preserves maximality in $G$. Under the quantitative SAT assumption, this gives subexponential algorithms on general graphs.

\begin{theorem}\label{thm:edge-domination}
Under \quantSAT, a deterministic $2^{\Oh(\edgepackingtime(k))}|G|^{\Oh(1)}$-time algorithm finds a maximal matching of at most $k$ edges in a simple undirected graph $G$, or reports that no edge dominating set of that size exists.
Both {\sc Minimum Maximal Matching} and {\sc Edge Dominating Set} admit exact optimization in $2^{\Oh(\edgepackingtime(n))}n^{\Oh(1)}$ time for $n\coloneqq |V(G)|$.
\end{theorem}

\paragraph{Organization.}
Section~\ref{sec:canonical} proves the frequency lemma and the canonical sparsification theorem.
Section~\ref{sec:algorithms} \ifpackingcompact compares the two SAT encodings\else gives the linear-size SAT encoding\fi\ and proves the running time.
Section~\ref{sec:weighted} treats covering and weighted objectives.
Section~\ref{sec:edge-domination} proves the edge domination result.
Section~\ref{sec:applications} gives applications to packing fixed graph patterns and asks what happens when the maximum set size grows with $k$ and whether exact optimization is possible with binary weights.

\subsection{Notation and input conventions}
All logarithms have base two unless written as $\ln$.
We write $|I|$ for the full explicit input length, including binary weights.
A \emph{packing} is a pairwise disjoint subfamily of the input family $\mathcal A\subseteq 2^U$.
For a subfamily $P$, the notation $\bigcup P$ denotes the union of its members.

We assume that input sets are nonempty and distinct.
Duplicate nonempty sets can be removed in the unweighted problems.
For weighted packing we keep a heaviest representative.
If empty sets are supplied as separately indexed candidates, a decision packing instance can select all available empty candidates and decrease its target accordingly, stopping when the target is met.
For weighted packing, we enumerate the number of selected empty candidates and take that many heaviest ones, using the residual budget on nonempty sets.
Empty sets are irrelevant to coverage.
These operations add polynomial factors only.
The case $k=0$ is immediate.
For packing we reject $k>\min\{n,|\mathcal A|\}$.

We fix an order on the original input sets and use it for all comparisons of packings.
Equal-cardinality subfamilies are compared by their sorted lists.
For two subfamilies $P$ and $Q$, we write $P\mathbin{\triangle}Q\coloneqq(P\setminus Q)\cup(Q\setminus P)$ for their \emph{symmetric difference}.
Equivalently, the earlier one contains the first set in their symmetric difference.
We use $\Oh_d$ to allow constants depending on $d$.
The packing problem for $d\le2$ is polynomial-time solvable, including exact optimization with rational weights, by the matching reduction in Section~\ref{sec:weighted}.
In the sparsification proofs we assume $d\ge2$.

\section{Canonical sparsification for Set Packing}\label{sec:canonical}

Let $A_1,\ldots,A_m$ be the input sets in their fixed
order, and let
$\mathcal A:=\{A_1,\ldots,A_m\}$. Let $U$ be the union of all the sets in ${\cal A}$. 
We represent a packing
$\{A_{i_1},\ldots,A_{i_k}\}$ by its increasing sequence
of indices $(i_1,\ldots,i_k)$.
We compare two packings of the same size
lexicographically: at the first position where their
index sequences differ, the packing with the smaller
index comes first.
If a $k$-packing exists, we denote the lexicographically
first one by $P$ and call it the \emph{canonical
$k$-packing}.

We prove Theorem~1.1 in two steps. For a chosen
$1\leq r\leq k$, we first construct a family
$\mathcal L$ of $r$-packings that contains every
$r$-subpacking of $P$, whenever $P$ exists.
We then apply the frequency lemma to obtain small
subfamilies of $\mathcal A$, one of which contains
all of $P$.

\subsection{Canonical representatives for unions}

Different $r$-packings may have the same union.
We retain only the lexicographically first
$r$-packing for each such union.
The following lemma shows that this replacement
preserves every $r$-subpacking of the canonical
$k$-packing.

\begin{lemma}\label{lem:same-union}
For $1\leq r\leq k$, there is a deterministic
algorithm that outputs the lexicographically first
$r$-packing for each union realized by an
$r$-packing. Its running time is
\[
  \left(
    \sum_{h=0}^{\min\{n,dr\}}
    \binom{n}{h}
  \right)|I|^{\Oh(1)}.
\]
If the canonical $k$-packing $P$ exists, then every
$Q\in\binom{P}{r}$ is the lexicographically first
$r$-packing with union $\bigcup Q$.
Consequently, every such $Q$ is output by the
algorithm.
\end{lemma}

\begin{proof}
Fix $Q\in\binom{P}{r}$ and let
$B:=\bigcup Q$.
Suppose, for a contradiction, that there is an
$r$-packing $Q'$ with $\bigcup Q'=B$ that is
lexicographically earlier than $Q$.
Every set in $P\setminus Q$ is disjoint from $B$.
Moreover, every set in $Q'$ is contained in $B$.
Thus, replacing $Q$ by $Q'$ gives another
$k$-packing
\(
  P':=(P\setminus Q)\cup Q'.
\)
Since $P\mathbin{\triangle}P'=Q\mathbin{\triangle}Q'$ and $Q'$ is lexicographically earlier than $Q$, the smallest-indexed input set in $P\mathbin{\triangle}P'$ belongs to $Q'$ and hence to $P'$. Thus $P'$ is lexicographically earlier than $P$, contradicting the choice of $P$.
Hence $Q$ is the lexicographically first
$r$-packing with union $B$.

\paragraph{Computing the lexicographically first packing
for each union.}
Let $h:=\min\{n,dr\}$. We use a dynamic programming
table indexed by pairs $(Y,j)$, where
$Y\subseteq U$, $|Y|\leq h$, and $0\leq j\leq r$.
The entry $T(Y,j)$ stores the lexicographically
first $j$-packing with union exactly $Y$, if one
exists, and is marked infeasible otherwise.
The entry $T(\emptyset,0)$ stores the empty packing.
Since all input sets are nonempty, the entries
$T(\emptyset,j)$ for $j\geq 1$ and $T(Y,0)$ for
$Y\neq\emptyset$ are marked infeasible.
We fill the table in increasing order of $j$.
Consider $Y\neq\emptyset$ and $j\geq 1$.
For every input set $A\in\mathcal A$ with
$A\subseteq Y$, if $T(Y\setminus A,j-1)$ is feasible,
we form the candidate
$T(Y\setminus A,j-1)\cup\{A\}$.
This is a $j$-packing with union $Y$, since every
set in $T(Y\setminus A,j-1)$ is contained in
$Y\setminus A$ and hence is disjoint from $A$.

Conversely, consider any $j$-packing $R$ with
union $Y$. For any $A\in R$, the remaining sets
form a $(j-1)$-packing with union $Y\setminus A$.
By the definition of the table, $T(Y\setminus A,j-1)$
is lexicographically no later than this remaining
packing. Inserting the same input set $A$ into two
increasing index sequences preserves their
lexicographic order. Therefore, the candidate
obtained by extending $T(Y\setminus A,j-1)$ with
$A$ is lexicographically no later than $R$.
It follows that the lexicographically first candidate
among all these extensions is precisely the
lexicographically first $j$-packing with union $Y$.
We store this candidate in $T(Y,j)$, or mark the
entry infeasible if no candidate exists.

Finally, every $r$-packing covers at most $dr$
elements, and hence at most $h$ elements.
We therefore output every feasible entry $T(Y,r)$.
This gives exactly the lexicographically first
$r$-packing for each union realized by an
$r$-packing.
The table has
\(
  (r+1)\sum_{s=0}^{h}\binom{n}{s}
\)
entries. Each entry can be computed by scanning
the input sets and comparing index sequences,
in time polynomial in $|I|$. This gives the
claimed running time.
\end{proof}

\subsection{A frequency lemma for candidate families}\label{sec:frequency}

Suppose that the canonical $k$-packing $P$ exists and
$1\leq r\leq k$. By Lemma~2.1, we can construct a list
$\mathcal L$ of $r$-packings that contains every
$r$-subpacking of $P$. Each member of $\mathcal L$ is an
$r$-element subfamily of the input family $\mathcal A$.
The union of all members of $\mathcal L$ therefore contains
every member of $P$. However, this union may be as large as
the entire input family $\mathcal A$. Our goal is to find a
small subfamily of $\mathcal A$ that still contains $P$.

We use the frequency of input sets among the members of
$\mathcal L$ to achieve this. Fix an integer $D\geq 2$.
Consider any nonempty subcollection
$\mathcal L'\subseteq\mathcal L$, and let
$t:=|\mathcal L'|$. We call an input set $A\in\mathcal A$
\emph{frequent} in $\mathcal L'$ if it belongs to at least
$t/D$ members of $\mathcal L'$. Since every member of
$\mathcal L'$ contains exactly $r$ input sets, the total
number of occurrences of input sets in $\mathcal L'$ is
$rt$. Consequently, at most $rD$ distinct input sets can
be frequent. Thus, if every member of $P$ is frequent in
the same subcollection $\mathcal L'$, the family of
frequent input sets gives the desired subfamily of size
at most $rD$.

To find a suitable subcollection of $\mathcal L$, we use
the following restriction. For any subfamily
$Z\subseteq\mathcal A$, define
$\mathcal L_Z := \{Q\in\mathcal L : Z\subseteq Q\}$.
That is, $\mathcal L_Z$ consists of all members of
$\mathcal L$ that contain every input set in $Z$.
Whenever $\mathcal L_Z$ is nonempty, let
$\mathcal F_Z$ denote the subfamily of input sets that
are frequent in $\mathcal L_Z$.

We first consider $Z=\emptyset$, for which
$\mathcal L_Z=\mathcal L$. If $P\subseteq F_\emptyset$,
we are done. Otherwise, we can obtain a suitable
subfamily $Z$ by repeatedly restricting the collection
of members of $\mathcal L$.
More precisely, start with $Z_0=\emptyset$. Suppose
that $Z_i\subseteq P$, $|Z_i|<r$, and
$\mathcal L_{Z_i}\neq\emptyset$. If
$P\subseteq F_{Z_i}$, we are done. Otherwise, choose
$A'_{i+1}\in P\setminus F_{Z_i}$ and set
$Z_{i+1}:=Z_i\cup\{A'_{i+1}\}$.
Since $A_{i+1}$ is not frequent in $\mathcal L_{Z_i}$,
it belongs to fewer than a $1/D$ fraction of its members.
Hence,
$|\mathcal L_{Z_{i+1}}| < |\mathcal L_{Z_i}|/D$.

We claim that this process must terminate with
$P\subseteq F_{Z_i}$ for some $i<r$. Indeed, otherwise,
after $r$ steps we would have $Z_r\subseteq P$ with
$|Z_r|=r$ and
\[
  |\mathcal L_{Z_r}|
  < \frac{|\mathcal L|}{D^r}
  \leq 1.
\]
However, $Z_r$ is an $r$-subpacking of $P$, so
$Z_r\in\mathcal L$. Since $Z_r$ contains itself,
we have $Z_r\in\mathcal L_{Z_r}$, contradicting
$|\mathcal L_{Z_r}|<1$.
Thus, some $Z_i$ of size less than $r$ satisfies
$P\subseteq F_{Z_i}$.

\begin{lemma}\label{lem:frequency}
Let $r\geq 1$ and $D\geq 2$ be integers, and let
$\emptyset\neq\mathcal L\subseteq\binom{\mathcal A}{r}$
satisfy $|\mathcal L|\leq D^r$.
For each $Z\subseteq\mathcal A$ with
\(
  \mathcal L_Z:=\{Q\in\mathcal L:Z\subseteq Q\}
  \neq\emptyset,
\)
let
\[
  F_Z:=
  \left\{
    A\in\mathcal A:
    |\{Q\in\mathcal L_Z:A\in Q\}|
    \geq \frac{|\mathcal L_Z|}{D}
  \right\}.
\]
There is a deterministic algorithm that outputs at most
$2^r|\mathcal L|$ sets of the form $F_Z$, each of size
at most $rD$, in time
\(
  2^r\bigl(|\mathcal A|+r|\mathcal L|\bigr)^{\Oh(1)}.
\)
Moreover, for every $P\subseteq\mathcal A$ with
$|P|\geq r$ and
$\binom{P}{r}\subseteq\mathcal L$, some output $F_Z$
satisfies
\(
  Z\subseteq P, |Z|<r, \text{ and } P\subseteq F_Z.
\)
\end{lemma}

\begin{proof}
For each $Q\in\mathcal L$ and each proper subset
$Z\subsetneq Q$, the algorithm outputs $F_Z$.
It computes $F_Z$ by scanning the members of
$\mathcal L$ and counting the occurrences of each
$A\in\mathcal A$ among those containing $Z$.
Since each member of $\mathcal L$ has $2^r-1$
proper subsets, the number of outputs is at most
$2^r|\mathcal L|$.
Fix $Q\in\mathcal L$ and a proper subset $Z\subsetneq Q$.
Let $t\coloneqq|\mathcal L_Z|$. Since $Q\in\mathcal L_Z$, we have $t\ge 1$.
Each of the $t$ members of $\mathcal L_Z$ has size $r$, so there are exactly
$rt$ pairs $(A,R)$ with $R\in\mathcal L_Z$ and $A\in R$.
By the definition of $F_Z$, each $A\in F_Z$ belongs to at least $t/D$
members of $\mathcal L_Z$. Hence $|F_Z|\cdot t/D\le rt$, and therefore
$|F_Z|\le rD$.
The claimed running time follows from the number of
outputs and the time needed to compute each $F_Z$.

Fix $P\subseteq\mathcal A$ with $|P|\geq r$ and
$\binom{P}{r}\subseteq\mathcal L$.
Every subset $Z\subseteq P$ with $|Z|<r$ is contained
in some $r$-element subset $Q$ of $P$. Since $Q\in\mathcal L$ and $Z\subsetneq Q$, we have
$Q\in\mathcal L_Z$, and the algorithm outputs $F_Z$. It therefore suffices to show that
$P\subseteq F_Z$ for some such $Z$.

We construct a sequence of subsets of $P$, starting
with $Z_0:=\emptyset$. Suppose that we have constructed
$Z_i\subseteq P$ with $|Z_i|=i<r$.
If $P\subseteq F_{Z_i}$, we are done.
Otherwise, choose
\(
  A'_{i+1}\in P\setminus F_{Z_i}
\)
and set
$Z_{i+1}:=Z_i\cup\{A'_{i+1}\}$.
Every member of $Z_i$ belongs to every
member of $\mathcal L_{Z_i}$, and hence belongs to
$F_{Z_i}$. Thus $A'_{i+1}\notin Z_i$, and
$|Z_{i+1}|=i+1$. Since $A'_{i+1}\notin F_{Z_i}$, it belongs to fewer than
$|\mathcal L_{Z_i}|/D$ members of $\mathcal L_{Z_i}$.
By the definition of $\mathcal L_{Z_{i+1}}$, this gives
\[
  |\mathcal L_{Z_{i+1}}|
  <\frac{|\mathcal L_{Z_i}|}{D}.
\]

We claim that this process must terminate with
$P\subseteq F_{Z_i}$ for some $i<r$.
Indeed, suppose otherwise, so that we perform $r$
steps. Repeated application of the above inequality gives
\[
  |\mathcal L_{Z_r}|
  <\frac{|\mathcal L|}{D^r}
  \leq 1.
\]
However, $Z_r\subseteq P$ and $|Z_r|=r$.
Since $\binom{P}{r}\subseteq\mathcal L$, we have
$Z_r\in\mathcal L$. By the definition of
$\mathcal L_{Z_r}$, this implies
\(
  Z_r\in\mathcal L_{Z_r},
\)
contradicting $|\mathcal L_{Z_r}|<1$.
\end{proof}

\subsection{Sparsification in terms of the universe size}

We first obtain a sparsifier whose size is bounded in
terms of the universe size $n:=|U|$. The main idea is to
apply Lemma~\ref{lem:same-union} with a suitable packing
size $r$. Since each $r$-packing covers at most $dr$
elements of $U$, the number of different unions, and
hence the number of members of the resulting family
$\mathcal L$, is bounded by the number of subsets of
$U$ of size at most $dr$. We can then apply
Lemma~\ref{lem:frequency} with an appropriate frequency
threshold.

\begin{theorem}\label{thm:universe-sparsification}
Let $I=(U,\mathcal A,k)$ be a $d$-Set Packing instance
with $n:=|U|$ and $k\geq 1$. For every integer
$2\leq s\leq n$, there is a deterministic algorithm
that enumerates a collection of subfamilies of
$\mathcal A$ satisfying the following properties:
\begin{enumerate}
\item[(i)] Each output subfamily contains at most
$6ns^{d-1}$ input sets.
\item[(ii)] If $\mathcal A$ contains $k$ pairwise disjoint sets, then at least one output subfamily contains every set of the canonical $k$-packing.
\item[(iii)] The total enumeration time is
\(
  2^{\Oh(d(n/s)\log s)}|I|^{\Oh(1)}.
\)
\end{enumerate}
\end{theorem}

\begin{proof}
Set
\[
  r:=\left\lceil\frac ns\right\rceil
  \qquad\text{and}\qquad
  M:=\sum_{j=0}^{\min\{dr,n\}}\binom nj.
\]
We first bound $M$, which is an upper bound on the
number of possible unions of $r$-packings.
For every $0\leq j\leq \min\{dr,n\}$, we have
\(
  1\leq s^{dr-j}.
\)
Consequently, using the binomial theorem and
$1+1/s\leq e^{1/s}$, we obtain
\begin{align*}
  M
  &\leq s^{dr}
      \sum_{j=0}^{\min\{dr,n\}}
      \binom nj s^{-j} \leq s^{dr}\left(1+\frac1s\right)^n \leq s^{dr}e^{n/s} \leq s^{dr}e^r \leq (3s^d)^r.
\end{align*}
The last inequality uses $e<3$ and $n/s\leq r$.
We therefore set
\(
  D:=3s^d,
\)
so that $M\leq D^r$.
We consider two cases.

\paragraph{Case 1: $k\leq r$.}
Apply Lemma~\ref{lem:same-union} with packing size $k$
to enumerate the lexicographically first $k$-packing
for each union realized by a $k$-packing. If no such
packing exists, the algorithm outputs the empty
collection. Otherwise, we output the lexicographically
first packing among the enumerated packings as a
single subfamily of $\mathcal A$.

By Lemma~\ref{lem:same-union}, the canonical
$k$-packing is retained. Since it is lexicographically
first among all $k$-packings, it is also the
lexicographically first packing in the enumerated
family. Thus, the output contains the canonical
$k$-packing.

\paragraph{Case 2: $k>r$.}
Apply Lemma~\ref{lem:same-union} with packing size $r$
to construct the family $\mathcal L$ consisting of the
lexicographically first $r$-packing for each union
realized by an $r$-packing. Since there are at most
$M$ possible unions, we have
\(
  |\mathcal L|\leq M\leq D^r.
\)
If $\mathcal L=\emptyset$, the algorithm outputs the empty collection and stops. In this case no $r$-packing exists, so no $k$-packing exists either, since $k>r$.
Otherwise, we apply Lemma~\ref{lem:frequency} to
$\mathcal L$ with parameters $r$ and $D$, and output
the resulting subfamilies $F_Z$.

We show that one of these subfamilies contains the
canonical $k$-packing, provided it exists. Let $P$
be the canonical $k$-packing. By
Lemma~\ref{lem:same-union}, every $r$-subpacking
$Q\in\binom{P}{r}$ is the lexicographically first
$r$-packing with union $\bigcup Q$. Therefore,
$\binom{P}{r}\subseteq\mathcal L$.
Since $|P|=k>r$, Lemma~\ref{lem:frequency} guarantees
that some output subfamily $F_Z$ satisfies
\(
  P\subseteq F_Z.
\)
This establishes property~(ii).

\paragraph{Output size and running time.}
In both cases, every output subfamily contains at most
$rD$ input sets. Since $s\leq n$, we have
$r=\lceil n/s\rceil\leq 2n/s$.
It follows that
\[
  rD\leq \frac{2n}{s}\cdot 3s^d
  =6ns^{d-1},
\]
establishing property~(i).
By Lemma~\ref{lem:same-union}, the family $\mathcal L$
can be constructed in time $M|I|^{\Oh(1)}$.
In Case~2, Lemma~\ref{lem:frequency} takes
\(
  2^r\bigl(|\mathcal A|+r|\mathcal L|\bigr)^{\Oh(1)}
\)
additional time. Using $|\mathcal L|\leq M$ and
$M\leq(3s^d)^r$, the total running time in either
case is bounded by
\(
  2^{\Oh(dr\log s)}|I|^{\Oh(1)}.
\)
Finally, $r\leq 2n/s$, giving the claimed running time
\(
  2^{\Oh(d(n/s)\log s)}|I|^{\Oh(1)}.
\)
This completes the proof.
\end{proof}

\subsection{Representative families for subpackings}

The construction in Lemma~\ref{lem:same-union} produces
a family of $r$-packings containing every $r$-subpacking
of the canonical $k$-packing. However, its running time
depends on the universe size $n$, since it considers all
possible unions of size at most $dr$. We now give an
alternative construction whose size and running time
depend on $k$ instead of $n$.

Throughout this subsection, we assume without loss of
generality that every input set has exactly $d$ elements.
Indeed, for each input set $A_j$, we can introduce
$d-|A_j|$ new elements that are private to $A_j$ and
replace $A_j$ by the resulting set of size $d$. All
new elements are distinct and lie outside the original
universe $U$. This replacement preserves disjointness
between input sets and hence preserves all packings.
It also preserves their weights and lexicographic order.
The modified instance has polynomial size, and we
continue to use the notation $U$ and $\mathcal A$ for
the modified instance.

We construct ordered lists
$\mathcal L_0,\ldots,\mathcal L_r$, starting with
$\mathcal L_0:=\{\emptyset\}$. At level $i$, for every
packing $Q\in\mathcal L_{i-1}$, we scan the entire input
family $\mathcal A$ and generate
$Q\cup\{A\}$ for every $A\in\mathcal A$ with $A\cap\bigcup Q=\emptyset$.
We order the generated packings by preference and retain
only the lexicographically first packing for each distinct union. We then
apply a representative-family computation to these
unions. The original packings corresponding to the
retained unions form $\mathcal L_i$.

The important point is that we scan all input sets in
$\mathcal A$ at every level, not just those appearing
in $\mathcal L_{i-1}$. Thus, an input set discarded at
an earlier level can still be used to generate a packing
at a later level.

\paragraph{Why can we discard packings?}

Suppose that the canonical $k$-packing $P$ exists, and
fix an $i$-subpacking $Q\subseteq P$. Define
$Y_Q:=\bigcup_{A\in P\setminus Q} A$.
Since every input set has exactly $d$ elements and
$P$ is a packing, we have
\(
  |Y_Q|=d(k-i).
\)
Consider any $i$-packing $R$ that avoids $Y_Q$, that is,
$\left(\bigcup_{A\in R}A\right)\cap Y_Q=\emptyset$.
Then $(P\setminus Q)\cup R$ is also a $k$-packing.
Moreover, if $R$ were preferred to $Q$, replacing $Q$
by $R$ would give a packing preferred to $P$.

For the weighted version, this follows because the
replacement adds the same weight
$\sum_{A\in P\setminus Q}w(A)$ to both packings.
If their weights are equal, their lexicographic
comparison is also unchanged: the common subfamily
$P\setminus Q$ is disjoint from both $Q$ and $R$.
Thus, the first differing input set is the same in
both comparisons.

This contradicts the choice of $P$. Consequently,
$Q$ is the preferred $i$-packing among all
$i$-packings avoiding $Y_Q$. We use this property
to ensure that $Q$ survives the representative-family
computation.

\begin{lemma}\label{lem:representative-subpackings}
Let $1\leq r\leq k$. Given a family $\mathcal A$ of
sets of size exactly $d$, with nonnegative rational
weights if supplied, there is a deterministic algorithm
that constructs ordered lists
$\mathcal L_0,\ldots,\mathcal L_r$ with the following
properties:
\begin{enumerate}
  \item[(i)] For every $0\leq i\leq r$, the list
  $\mathcal L_i$ contains at most
  \(
    \binom{dk}{di}
  \)
  packings of $i$ input sets.

  \item[(ii)] If $\mathcal A$ contains $k$ pairwise disjoint sets, let $P$ be the lexicographically first maximum-weight $k$-packing. Then $\binom{P}{i}\subseteq\mathcal L_i$ for every $0\le i\le r$.

  \item[(iii)] The total construction time is polynomial
  in $|I|$ and
  \(
    \max_{0\leq i\leq r}\binom{dk}{di}.
  \)
\end{enumerate}
\end{lemma}

\begin{proof}
We describe how to construct $\mathcal L_i$ from
$\mathcal L_{i-1}$.
For every $Q\in\mathcal L_{i-1}$ and every
$A\in\mathcal A$ disjoint from $\bigcup Q$, generate
the packing $Q\cup\{A\}$. Order all generated packings
by preference.
Since every input set has exactly $d$ elements, the
union of every generated $i$-packing has exactly
$di$ elements. We first scan the ordered collection
and retain only the first packing for each distinct
union. Let $\mathcal C_i$ denote the resulting ordered
family of distinct unions, with each union associated
with its retained packing.
We now apply the minimum-weight representative-family
theorem of Fomin, Lokshtanov, Panolan, and Saurabh
\cite{Packing-FLPS} in the uniform matroid of
rank $dk$. We use
\(
  p:=di,\text{ and } q:=d(k-i),
\)
so that $p+q=dk$. Assign integer weight $j$ to the $j$-th member of
$\mathcal C_i$. Since these weights are distinct, the
minimum-weight member of $\mathcal C_i$ disjoint from
any given set $Y$ is precisely the first member of
$\mathcal C_i$ disjoint from $Y$.
The representative-family theorem gives a subfamily
of size at most
$\binom{p+q}{p}=\binom{dk}{di}$
that preserves this minimum-weight set for every
$Y$ of size at most $q$, whenever a member disjoint
from $Y$ exists. In particular, it preserves the first
member of $\mathcal C_i$ disjoint from every such $Y$,
without explicitly enumerating these forbidden sets.
We define $\mathcal L_i$ to consist of the original
packings associated with the retained unions.
This establishes property~(i).

\paragraph{Why every subpacking of $P$ survives.}
We prove property~(ii) by induction on $i$.
The claim is immediate for $i=0$, since
$\mathcal L_0=\{\emptyset\}$.
Suppose that
$\binom{P}{i-1}\subseteq\mathcal L_{i-1}$,
and fix any $Q\in\binom{P}{i}$.
For every $A\in Q$, the packing
$Q\setminus\{A\}$ belongs to $\mathcal L_{i-1}$
by the induction hypothesis. Extending it by $A$
therefore generates $Q$ at level $i$. Recall that
\(
  Y_Q:=\bigcup_{A\in P\setminus Q}A.
\)
By the exchange argument above, 
$Q$ is the first $i$-packing in the enumeration that avoids $Y_Q$.
In particular, $Q$ is the first generated packing
for its union, since every packing with the same
union as $Q$ also avoids $Y_Q$. Thus, the union
$\bigcup Q$ belongs to $\mathcal C_i$ and is its
first member disjoint from $Y_Q$.
Moreover,
$|Y_Q|=d(k-i)=q$.
By the guarantee of the representative-family
computation, $\bigcup Q$ is retained. Consequently,
the original packing associated with $\bigcup Q$
is $Q$, and hence $Q\in\mathcal L_i$.
This completes the induction and proves property~(ii).

\paragraph{Running time.}
At level $i$, we generate at most
\(
  |\mathcal A|\cdot|\mathcal L_{i-1}|
\)
candidate packings. Their weights and lexicographic
order can be compared in time polynomial  in $|I|$.

For completeness, we describe a deterministic
representation of the uniform matroid used above.
Take as its ground set all elements of the modified
universe, adding unused elements if necessary to
ensure that the ground set has at least $dk$ elements.
Its size is polynomial in $|I|$.
Choose a prime field $\mathbb F_\ell$ with $\ell$
larger than the size of this ground set. A Vandermonde
matrix with $dk$ rows, assigning a distinct field
element to each ground-set element, represents the
uniform matroid of rank $dk$: every collection of at
most $dk$ columns is linearly independent. Such a
prime can be found deterministically in polynomial
time.

The representative-family computation takes a number
of field operations polynomial in the number of
candidate packings, $dk$, and $\binom{dk}{di}$.
The field elements have polynomial bit length, so the
computation also has polynomial bit complexity in
these quantities.
Summing over the $r$ levels gives a total construction
time polynomial in $|I|$ and
\(
  \max_{0\leq i\leq r}\binom{dk}{di}.
\)
This proves property~(iii).
\end{proof}

\paragraph{An exact packing algorithm.}
When $r=k$, Lemma~\ref{lem:representative-subpackings}
gives
$|\mathcal L_k|\leq\binom{dk}{dk}=1$.
Moreover, if a $k$-packing exists, the list contains
the preferred $k$-packing. Thus, $\mathcal L_k$ is
empty if no $k$-packing exists, and otherwise contains
exactly the cononical $k$-packing.
We denote this exact algorithm by
$\textsc{LocalPacking}$. Its running time is
\(
  2^{\Oh(dk)}|I|^{\Oh(1)},
\)
since every intermediate binomial coefficient is
at most $2^{dk}$.

\subsection{Sparsification Parameterized by the Solution Size}
\label{sec:solution-sparsification}

We now show how to obtain a sparsifier whose size depends on
the solution size $k$, rather than on the size of the universe.
The main idea is to apply Lemma~\ref{lem:frequency} to the family
$\mathcal{L}_r$ constructed in
Lemma~\ref{lem:representative-subpackings}.
Recall that $\mathcal{L}_r$ contains every $r$-subpacking of
the preferred $k$-packing, whenever such a packing exists.
Moreover, the bound on the size of $\mathcal{L}_r$ allows us
to choose the frequency threshold independently of the size
of the input.

\begin{theorem}
\label{thm:solution-sparsification}
Let $d\geq 2$ and $1\leq r\leq k/2$ be integers. Given a family $\mathcal{A}$ of $d$-element sets
and a target integer $k$, there is a deterministic algorithm
that enumerates a collection of subfamilies of $\mathcal{A}$
with the following guarantees.
\begin{enumerate}[label=\textup{(\roman*)}]
    \item The collection contains at most
    $2^r\binom{dk}{dr}$ subfamilies, each of size at most
    $r(3\lceil k/r\rceil)^d$.

    \item If $\mathcal{A}$ contains $k$ pairwise disjoint sets, then at least one of
    the enumerated subfamilies contains the lexicographically first maximum-weight $k$-packing. This guarantee also holds when the input
    sets have nonnegative rational weights.

    \item The total enumeration time is
    $2^{\Oh_d(r\log(k/r))}|I|^{\Oh(1)}$.
\end{enumerate}
\end{theorem}

\begin{proof}
Let $\mathcal{L}:=\mathcal{L}_r$ be the family of
$r$-packings constructed using
Lemma~\ref{lem:representative-subpackings}.
If $\mathcal{L}=\emptyset$, then no $k$-packing exists,
and we return an empty collection.
By Lemma~\ref{lem:representative-subpackings} and the
standard upper bound on binomial coefficients, we have
\[
    |\mathcal{L}|
    \leq \binom{dk}{dr}
    \leq \left(\frac{ek}{r}\right)^{dr}
    \leq (3\lceil k/r\rceil)^{dr}.
\]
Thus, setting
\(
    D:=(3\lceil k/r\rceil)^d,
\)
we have $|\mathcal{L}|\leq D^r$, as required by
Lemma~\ref{lem:frequency}.
We apply Lemma~\ref{lem:frequency} to $\mathcal{L}$
with this choice of $D$ and output the resulting
subfamilies of $\mathcal{A}$.
By Lemma~\ref{lem:frequency}, the number of output
subfamilies is at most
\(
    2^r|\mathcal{L}|
    \leq 2^r\binom{dk}{dr},
\)
and each of them contains at most
\(
    rD=r(3\lceil k/r\rceil)^d
\)
sets. This establishes (i).

To establish (ii), suppose that ${P}$ is the
preferred $k$-packing.
By Lemma~\ref{lem:representative-subpackings},
we have
\(
    \binom{{P}}{r}\subseteq\mathcal{L}.
\)
Consequently, Lemma~\ref{lem:frequency} guarantees
the existence of a subfamily $\mathcal{F}_Z$ among
the output subfamilies such that
$\mathcal{P}\subseteq\mathcal{F}_Z$.

It remains to bound the running time.
Let $M:=\binom{dk}{dr}$.
Since $di\leq dr\leq dk/2$ for every $0\leq i\leq r$,
we have
$\binom{dk}{di}\leq\binom{dk}{dr}=M$.
Hence, by Lemma~\ref{lem:representative-subpackings},
the family $\mathcal{L}$ can be constructed in time
$(|I|+M)^{\Oh(1)}$.
Furthermore, by Lemma~\ref{lem:frequency}, the output
subfamilies can be enumerated in time
$2^r(|\mathcal{A}|+rM)^{\Oh(1)}$.
Using
\[
    M\leq \left(\frac{ek}{r}\right)^{dr}
      =2^{\Oh_d(r\log(k/r))},
\]
and noting that $k/r\geq 2$, we obtain the claimed
running time.
\end{proof}

We are now ready to prove our main sparsification theorem.

\begin{proof}[Proof of Theorem~\ref{thm:main-structural}]
We apply
Theorem~\ref{thm:solution-sparsification} with
$r:=\lfloor k/s\rfloor$.
Since $2\leq s\leq k$, we have
$1\leq r\leq k/2$ and $k/(2s)\leq r\leq k/s$.
In particular, $\lceil k/r\rceil\leq 2s$.
Therefore, each output subfamily contains at most
\[
    r(3\lceil k/r\rceil)^d
    \leq \frac{k}{s}(6s)^d
    = 6^dks^{d-1}
\]
sets.
Moreover, by Theorem~\ref{thm:solution-sparsification}, if a $k$-packing exists, then at least one of the output subfamilies contains the preferred $k$-packing.
This guarantee also holds when the input sets have nonnegative rational weights.
Finally, since
\[
    r\log(k/r)
    \leq \frac{k}{s}\log(2s)
    \leq \frac{2k}{s}\log s,
\]
the total enumeration time is
\(
    2^{\Oh_d((k/s)\log s)}|I|^{\Oh_d(1)},
\)
as required.
\end{proof}

In particular, for every fixed $\rho>0$, by choosing
$s$ to be a sufficiently large constant depending only
on $d$ and $\rho$, Theorem~\ref{thm:main-structural}
enumerates subfamilies of size $\Oh_{d,\rho}(k)$ in total
time $2^{\rho k}|I|^{\Oh_d(1)}$.
For instances with $k<s$, we can use the algorithm
\textsc{LocalPacking} directly.

\section{From sparse families to SAT}\label{sec:algorithms}
The sparsification algorithm in the proof of Theorem~\resultref{thm:main-structural} reduces the problem to the following question.
Given one output family $\mathcal B$, does it contain $k$ pairwise disjoint sets?
Our first encoding uses one bit for each member of $\mathcal B$. It gives a 3-CNF whose number of clauses is linear in $|\mathcal B|$ for fixed $d$.
\ifpackingcompact
Our second encoding describes a packing by naming its $k$ members. We show how to give each member a short name, which lets us apply the SAT bound in terms of the number of variables.
\fi

\subsection{One bit for each candidate set}
To bound the number of sets selected from a given list of candidates, we use the following lemma of Kundu et al.~\cite{Packing-XA1}.

\begin{lemma}\label{lem:cardinality}
Let $X\coloneqq(x_1,\ldots,x_t)$ be a list of $t\ge1$ Boolean variables, and let $0\le b\le t$ be an integer. In polynomial time one can construct a 3-CNF $C_{\le b}(X)$ with $\Oh(t)$ clauses and $\Oh(t)$ variables in total, including the input variables. Fix any assignment to $X$.
\begin{itemize}
\item If at most $b$ inputs are one, there is exactly one assignment to the auxiliary variables that satisfies $C_{\le b}(X)$ together with the fixed inputs.
\item If more than $b$ inputs are one, there is no such assignment.
\end{itemize}
\end{lemma}

We also need to select \emph{exactly} $k$ of $m$ candidates. At most $k$ may be selected and at most $m-k$ may be unselected. Thus for a list $X$ of $m\ge1$ selection bits and $0\le k\le m$, we use
\[
  C_{=k}(X)\coloneqq C_{\le k}(X)\land C_{\le m-k}(\overline X),
\]
where $\overline X$ is the list of negated selection bits. In the second formula we substitute $\neg x_i$ for its $i$th input. We give the two formulas separate auxiliary variables. The conjunction still has $\Oh(m)$ variables and clauses.

\begin{lemma}\label{lem:encoding}
Given a family $\mathcal B$ of $m$ nonempty sets of size at most $d$ and a target $k$, we can construct in polynomial time a 3-CNF with $\Oh(dm)$ variables and clauses. A selection of sets extends to a satisfying assignment exactly when it is a $k$-packing.
\end{lemma}
\begin{proof}
Without loss of generality assume that $1\le k\le m$. Let $X$ be the list of selection bits $x_A$, one for each $A\in\mathcal B$. For each $u\in\bigcup\mathcal B$, let $X_u$ be the sublist consisting of those $x_A$ for which $u\in A$. We construct the formula
\[
  \Phi\coloneqq
     \underbrace{C_{=k}(X)}_{\text{choose exactly }k\text{ sets}}
     \;\land\;
     \underbrace{\bigwedge_{u\in\bigcup\mathcal B} C_{\le1}(X_u)}_
                {\text{use each element at most once}}.
\]
Every occurrence of $x_A$ refers to the same selection bit. Each copy of the cardinality formula has its own auxiliary variables.

Fix a selection $P\subseteq\mathcal B$ by setting $x_A=1$ exactly for $A\in P$. The first test accepts exactly when $|P|=k$. In the list $X_u$, the number of ones is the number of members of $P$ containing $u$. Hence the test for $u$ fails exactly when two chosen sets share $u$. All element tests pass precisely when the chosen sets are pairwise disjoint. When every test passes, their auxiliary assignments together satisfy $\Phi$. A failed test rules out every extension.

The first test has size $\Oh(m)$. To bound the total size of the element tests, fix a candidate $A$. Its bit $x_A$ occurs in one list $X_u$ for each $u\in A$. Therefore $\sum_{u\in\bigcup\mathcal B}|X_u|=\sum_{A\in\mathcal B}|A|\le dm$. Lemma~\resultref{lem:cardinality} bounds the size of each element test by $\Oh(|X_u|)$, which gives the claimed bound for $\Phi$. We construct the lists by scanning the input sets.
\end{proof}

The sparsifier parameter $s$ determines the running time. Increasing $s$ reduces the time spent enumerating families, while the bound on the number of candidates per family grows as $ks^{d-1}$. For notational convenience, we define
\[
S_d(k):=
\frac{k\,\eta(k)^{1-1/d}}
{\lambda(k)^{1/(2d)}}.
\]

\begin{theorem}\label{thm:packing-simple}\ifpackingcompact\else\label{thm:packing-algorithm}\fi
Under \quantSAT, for fixed $d\ge2$, a deterministic algorithm for {\sc $d$-Set Packing} that runs in time $2^{\Oh_d(S_d(k))}|I|^{\Oh_d(1)}$.
\end{theorem}
\begin{proof}
Write $L\coloneqq\lam(k)$ and $H\coloneqq\et(k)$. By the time bound in the proof of Theorem~\resultref{thm:main-structural}, enumeration takes $2^{\Oh_d(k\log s/s)}|I|^{\Oh(1)}$ time. By Lemma~\resultref{lem:encoding}, each formula has at most $C_dks^{d-1}$ clauses for a constant $C_d\ge1$. Some formula is satisfiable exactly when the input has a $k$-packing.

By Lemma~\ref{lem:encoding}, each formula has at most
$C_dks^{d-1}$ clauses. Let $M$ denote the number of clauses
in such a formula. By \quantSAT, testing its satisfiability
takes time $2^{O(M/\sqrt{\lambda(M)})}$.
Since $M\le C_dks^{d-1}$, the function
$x/\sqrt{\lambda(x)}$ is increasing, and
$C_dks^{d-1}\ge k$, we obtain
\[
\frac{M}{\sqrt{\lambda(M)}}
=O_d\left(\frac{ks^{d-1}}{\sqrt{\lambda(k)}}\right)
=O_d\left(\frac{ks^{d-1}}{\sqrt L}\right).
\]
Combining this with the enumeration time, the total
running time is
\(
2^{O_d\left(
\frac{k\log s}{s}
+\frac{ks^{d-1}}{\sqrt L}
\right)}|I|^{O(1)}.
\)
%
%
We take $s\coloneqq\lceil L^{1/(2d)}H^{1/d}\rceil$. 
Then, 
$\log s=\Oh_d(H)$. Each term in the exponent is then $\Oh_d(kH^{1-1/d}/L^{1/(2d)})$, as claimed. 
\end{proof}

\ifpackingcompact
\subsection{Short addresses for the chosen sets}
Lemma~\resultref{lem:encoding} uses one bit for every candidate set, although a packing chooses only $k$ sets. Can we describe just those $k$ choices?
We partition the candidates into short lists, called \emph{blocks}, and enumerate how many sets the packing takes from each block. Once these counts are fixed, each choice can be specified by its position in a known block.

\begin{lemma}\label{lem:packing-address}
Fix constants $a\ge0$ and $C\ge1$. Given a target $k\ge2$ and a family $\mathcal B$ of at most $Ck\lam(k)^a$ nonempty sets, a deterministic algorithm enumerates at most $2^{\Oh(k/\lam(k))}$ CNF formulas with the following guarantees.
\begin{enumerate}[label=\textup{(\roman*)}]
\item The family $\mathcal B$ contains a $k$-packing if and only if at least one of the formulas is satisfiable.
\item Each formula has $\Oh(k\et(k))$ variables, $\Oh(k^3)$ clauses, and width $\Oh(\et(k))$.
\end{enumerate}
The total running time is $2^{\Oh(k/\lam(k))}|I|^{\Oh(1)}$, where $|I|$ is the input length. The hidden constants may depend on $a$ and $C$.
\end{lemma}
\begin{proof}
Let $m\coloneqq|\mathcal B|$ and $L\coloneqq\lam(k)$. Without loss of generality assume that $k< m$.

\emph{Choosing the blocks.}
We aim for about $k/L^2$ blocks so that we can enumerate their counts. Let $b\coloneqq\lceil k/L^2\rceil$ and $B\coloneqq\lceil m/b\rceil$. We partition the family in input order into consecutive blocks $B_1,\ldots,B_q$ of at most $B$ sets, filling each block except possibly the last. Thus $q=\lceil m/B\rceil\le b$. Each block has at most $B\le 1+CL^{a+2}$ sets, so a position within a block takes $\ell\coloneqq\max\{1,\lceil\log_2 B\rceil\}=\Oh(\et(k))$ bits.

\emph{Fixing the counts.}
For each block $B_i$, we try every count $t_i$ from zero to $\min\{k,|B_i|\}$. There are at most $(k+1)^q=2^{\Oh(k/L)}$ vectors to try, since $q\le\lceil k/L^2\rceil$ and $\log_2(k+1)\le L$. For each vector $t\coloneqq(t_1,\ldots,t_q)$ with $\sum_i t_i=k$, we construct one formula $\Phi_t$. It asks whether a packing takes exactly $t_i$ sets from each block $B_i$.

\emph{Variables.}
We give the first $t_1$ slots to $B_1$, the next $t_2$ slots to $B_2$, and so on. For each slot $p\in\{1,\ldots,k\}$, let $i(p)$ denote its assigned block index. We number the sets in $B_i$ as $A_{i,0},\ldots,A_{i,|B_i|-1}$.
Slot $p$ has $\ell$ Boolean variables $x_{p,1},\ldots,x_{p,\ell}$. If their binary value is $u$, the slot selects $A_{i(p),u}$, provided $u<|B_{i(p)}|$. These $k\ell$ bits are all the variables of $\Phi_t$.

\emph{Clauses.}
For an $\ell$-bit address $u=(u_1,\ldots,u_\ell)$, let $D_p(u)$ be the clause that forbids slot $p$ from taking address $u$. It contains one literal for each bit, namely $x_{p,h}$ if $u_h=0$ and $\neg x_{p,h}$ if $u_h=1$. Thus $D_p(u)$ is false exactly when all $\ell$ bits of slot $p$ agree with $u$. The formula $\Phi_t$ is the conjunction of the following clauses.
\begin{enumerate}[label=\textup{(\roman*)}]
\item \emph{Legal addresses.} For each slot $p$ and each integer $u$ with $|B_{i(p)}|\le u<2^\ell$, we include $D_p(u)$. Every remaining address names a set in the assigned block.
\item \emph{Disjoint choices.} For each pair of slots $p<p'$ and each pair of legal addresses $u,v$ for those slots, respectively, we include $D_p(u)\lor D_{p'}(v)$ whenever $A_{i(p),u}\cap A_{i(p'),v}\ne\varnothing$. This clause forbids precisely the simultaneous choice of those two addresses.
\end{enumerate}

\emph{Correctness.}
In a satisfying assignment, (i) makes each slot select a set and (ii) makes the selected sets pairwise disjoint. Two slots cannot select the same set, since each input set is nonempty and hence intersects itself. The $k$ slots therefore select a packing with exactly $t_i$ members in each $B_i$. Conversely, given a $k$-packing $P$, the algorithm enumerates the vector with $t_i\coloneqq|P\cap B_i|$. In each block we assign its slots the addresses of the members of $P\cap B_i$, in any order. All addresses are legal and their sets are pairwise disjoint, so the assignment satisfies $\Phi_t$.

\emph{Size and construction time.}
Each $\Phi_t$ uses $k\ell$ variables. Clauses of type (i) have width $\ell$ and clauses of type (ii) have width $2\ell$. There are at most $k2^\ell$ clauses of type (i) and at most $\binom{k}{2}B^2$ of type (ii). Since $2^\ell\le 2B$ and $B\le 1+CL^{a+2}$, the total is $\Oh_{a,C}(k^2 L^{2a+4})=\Oh_{a,C}(k^3)$ for fixed $a$. Testing intersections directly on the input sets takes polynomial time per count vector, giving the stated total running time.
\end{proof}

\begin{theorem}\label{thm:packing-algorithm}
Under \quantSAT, for every fixed $d\ge2$, a deterministic algorithm for {\sc $d$-Set Packing} 
running  in time
\(
  2^{\Oh_d\!\left(k\et(k)^4/\sqrt{\lam(k)}\right)}|I|^{\Oh_d(1)}.
\)
\end{theorem}
\begin{proof}
Let $L\coloneqq\lam(k)$ and $H\coloneqq\et(k)$. We handle $k<2$ directly. For $k\ge2$, we use the construction in the proof of Theorem~\resultref{thm:main-structural} with $s\coloneqq\lceil\sqrt L\rceil$. With this choice, $\log s=\Oh(H)$, so enumerating the subfamilies takes $2^{\Oh_d(kH/\sqrt L)}|I|^{\Oh(1)}$ time. Each subfamily contains at most $6^dks^{d-1}=\Oh_d(kL^{(d-1)/2})$ candidates. Hence Lemma~\resultref{lem:packing-address} applies with $a=(d-1)/2$ and produces at most $2^{\Oh_d(k/L)}$ formulas per subfamily.

We test these formulas for satisfiability. If the input has a $k$-packing, the sparsifier preserves one in some subfamily, and the lemma gives a satisfiable formula for that subfamily. 
If every formula is unsatisfiable, we report that no $k$-packing exists.

It remains to bound the time for one SAT test. By Lemma~\resultref{lem:packing-address}, each formula has $N=\Oh_d(kH)$ occurring variables, width $w=\Oh_d(H)$, and $\Oh_d(k^3)$ clauses. We use the variable bound in \quantSAT. Choose a constant $C_d\ge1$ such that $N\le C_d kH$. Since $x/\sqrt{\lam(x)}$ and $\et(x)$ are increasing, we may evaluate the bound at $C_d kH$. We have $\lam(C_d kH)\ge L$ and $\et(C_d kH)=\Oh_d(H)$. Thus the exponent for one test is
\[
  \Oh\!\left(w^2\,\frac{N}{\sqrt{\lam(N)}}\,\et(N)\right)
  =\Oh_d\!\left(H^2\cdot\frac{kH}{\sqrt L}\cdot H\right)
  =\Oh_d\!\left(\frac{kH^4}{\sqrt L}\right).
\]
Enumerating the subfamilies and their formulas adds $\Oh_d(kH/\sqrt L+k/L)$ to the exponent. Both terms are bounded by $\Oh_d(kH^4/\sqrt L)$, which gives the stated running time.
\end{proof}

\fi

\subsection{Consequences for the universe size and subexponential time}

For convenience, define
\(
T(k):=\frac{k\,\eta(k)^4}{\sqrt{\lambda(k)}}.
\)

\begin{corollary}\label{cor:packing-universe}
Under \quantSAT, for every fixed $d\ge2$, a deterministic algorithm finds a maximum-cardinality packing in a family of sets of size at most $d$ on an $n$-element universe in time $2^{\Oh_d(\packingtime(n))}|I|^{\Oh_d(1)}$.
\end{corollary}
\begin{proof}
Every packing has at most $n$ members, since its sets are nonempty and pairwise disjoint. Removing a set from a packing gives a packing of the next smaller size. We therefore use Theorem~\resultref{thm:packing-algorithm} to search by bisection for the largest feasible $k$ between $0$ and $\min\{n,|\mathcal A|\}$, retaining a packing of that size. Since $\packingtime$ is increasing and every query has $k\le n$, the logarithmic number of calls gives the stated running time.
\end{proof}

We now ask what follows if {\sc 3-SAT} admits a subexponential algorithm with no specified rate of improvement.

\begin{corollary}\label{cor:packing-sat-equivalence}
For every fixed $d\ge3$, the following are equivalent.
\begin{enumerate}[label=\textup{(\roman*)}]
\item {\sc 3-SAT} on a formula $\Phi$ with $N$ variables admits a deterministic $2^{o(N)}|\Phi|^{\Oh(1)}$ algorithm.
\item {\sc $d$-Set Packing} with target $k$ admits a deterministic $2^{o(k)}|I|^{\Oh_d(1)}$ algorithm.
\end{enumerate}
\end{corollary}
\begin{proof}
Suppose \textup{(i)} holds. Fix an integer $s\ge2$. For $k\ge s$, the construction in the proof of Theorem~\resultref{thm:main-structural} enumerates subfamilies in time $2^{\Oh_d(k\log(s)/s)}|I|^{\Oh(1)}$. Each subfamily contains at most $6^dks^{d-1}$ sets. For fixed $d$ and $s$, Lemma~\resultref{lem:encoding} therefore gives a 3-CNF with $\Oh_{d,s}(k)$ variables per subfamily. Testing one formula takes $2^{o(k)}|I|^{\Oh_d(1)}$ time, and some formula is satisfiable exactly when a $k$-packing exists.

For $k<2$ we decide the instance directly. For $k\ge2$, we run the procedures for $s=2,\ldots,k$ in round-robin order and return the first answer. For each fixed $s$ and all $k\ge s$, this takes at most a polynomial factor more time than the procedure for that $s$. Given any $\delta>0$, we can fix $s$ large enough that the enumeration exponent is at most $\delta k/2$, since $\log(s)/s$ tends to zero. For this $s$, the exponent for each SAT test is at most $\delta k/2$ for all sufficiently large $k$. This proves \textup{(ii)}.

Conversely, suppose \textup{(ii)} holds. Given a graph, we form the family of vertex triples that induce triangles. A packing of $k$ such triples is exactly a collection of $k$ vertex-disjoint triangles. Since $d\ge3$, \textup{(ii)} gives a subexponential algorithm in $k$ for {\sc Triangle Packing}. Proposition~3 of Bj\"orklund et al.~\cite{Packing-BHKK} then gives \textup{(i)}.
\end{proof}

\section{Set Cover, Maximum Coverage, and weighted packing}\label{sec:weighted}
So far we have studied {\sc $d$-Set Packing}, where the chosen sets must be pairwise disjoint. We now turn to covering problems, where the chosen sets may overlap. In {\sc $d$-Set Cover} we ask whether at most $k$ sets cover the entire universe. In \MC\ we choose at most $k$ sets to maximize the number of distinct elements they cover. To apply our packing results, we assign each covered element to one chosen set that contains it. The resulting pieces are disjoint and have the same union as the chosen sets.

\subsection{Reducing covering to packing}
Let $\mathcal A$ be the input family on $U$, and let $n\coloneqq |U|$. Its \emph{nonempty downward closure} is the family $\mathcal D$ of all nonempty subsets of members of $\mathcal A$. Each input set contributes at most $2^d-1$ pieces to $\mathcal D$. For each $B\in\mathcal D$, we record one input set $A(B)$ containing $B$.

\begin{lemma}\label{lem:downward}
Fix $d\ge1$. Given a family $\mathcal A$ of sets of size at most $d$, a budget $0\le k\le|\mathcal A|$, and a threshold $0\le t\le\min\{n,dk\}$, we can construct in polynomial time a family $\mathcal F_t$ of sets of size exactly $d$ such that the following are equivalent.
\begin{enumerate}[label=\textup{(\roman*)}]
\item At most $k$ members of $\mathcal A$ cover at least $t$ elements of $U$.
\item The family $\mathcal F_t$ contains a $k$-packing.
\end{enumerate}
From any such packing we can obtain, in polynomial time, at most $k$ input sets covering at least $t$ elements.
\end{lemma}
\begin{proof}
Let $Z$ be a set of $dk-t$ fresh elements disjoint from $U$. We form $\mathcal F_t$ by including every set $B\cup Q$ with $B\in\mathcal D\cup\{\varnothing\}$, $Q\subseteq Z$, and $|Q|=d-|B|$. Allowing $B=\varnothing$ lets us fill a position even when the cover uses fewer than $k$ sets. For fixed $d$, each piece has at most $(dk+1)^d$ choices for $Q$. Since $k\le|\mathcal A|$, we can list the whole family in polynomial time.

Suppose at most $k$ input sets cover $s\ge t$ elements. Assigning each covered element to the first of these sets that contains it gives disjoint pieces with total size $s$. We place the nonempty pieces in $k$ positions and leave the other positions empty. To enlarge every position to size $d$, we need $dk-s$ fresh elements in total. Since $dk-s\le |Z|$, we can use a different fresh element for every addition. The resulting $k$ sets are pairwise disjoint members of $\mathcal F_t$.

Conversely, a $k$-packing in $\mathcal F_t$ uses exactly $dk$ distinct elements. At most $dk-t$ of them belong to $Z$, so at least $t$ belong to $U$. Intersecting each packing member with $U$ gives its original piece $B$. For each nonempty piece we return the recorded set $A(B)$, omitting duplicates. These at most $k$ input sets cover all the original elements used by the packing.
\end{proof}

\begin{theorem}\label{thm:unweighted-covering}
Under \quantSAT, for every fixed $d\ge1$, a deterministic algorithm finds at most $k$ input sets covering the largest possible number of elements in time $2^{\Oh_d(\packingtime(k))}|I|^{\Oh_d(1)}$, provided each input set has size at most $d$. In particular, it finds a cover of size at most $k$ if one exists and otherwise reports that no such cover exists.
\end{theorem}
\begin{proof}
We cap $k$ at $|\mathcal A|$. For {\sc $d$-Set Cover} we reject if $n>dk$ and otherwise use the threshold $t=n$. For \MC\ we find the largest feasible threshold by binary search between $0$ and $\min\{n,dk\}$. For each threshold we construct $\mathcal F_t$ by Lemma~\resultref{lem:downward} and test for a $k$-packing. For $d\ge2$ we apply Theorem~\resultref{thm:packing-algorithm}. For $d=1$ we simply count distinct singletons. The lemma converts a packing at the required threshold into a solution in the original family. Each test preserves $d$ and $k$, and the polynomial construction time and logarithmic number of tests give the stated running time.
\end{proof}

\subsection{Preserving a maximum-weight packing}

We now give each input set $A\in\mathcal A$ a nonnegative rational weight $w(A)$. We seek a packing of at most $k$ sets of maximum total weight. This objective also captures coverage with nonnegative element weights $u(x)$. We give each piece $B$ in the downward closure $\mathcal D$ weight $u(B)\coloneqq\sum_{x\in B}u(x)$. Partitioning a covered union among its chosen sets gives disjoint pieces of the same total weight. Conversely, replacing each piece in a packing by its recorded containing set can only increase the covered weight and uses at most one set per piece. Thus the two optima agree for the same budget.

\begin{corollary}\label{cor:weighted-structural}
Fix $d\ge2$ and $\rho>0$. Given a family $\mathcal A$ of sets of size at most $d$, nonnegative binary rational set weights, and a budget $k\ge0$, a deterministic algorithm enumerates subfamilies of $\mathcal A$ in time $2^{\rho k}|I|^{\Oh_d(1)}$ with the following guarantees.
\begin{enumerate}[label=\textup{(\roman*)}]
\item Each output subfamily contains at most $C_{d,\rho}k$ input sets.
\item Some output subfamily contains a maximum-weight packing among all packings of at most $k$ sets in $\mathcal A$.
\end{enumerate}
\end{corollary}
\begin{proof}
Fix a cardinality $j\ge1$. The preference order in Theorem~\resultref{thm:solution-sparsification} compares $j$-packings first by total weight, breaking ties by the lexicographic order of their input indices. Hence, whenever a $j$-packing exists, the preferred one has maximum weight among all $j$-packings. With the fixed-$\rho$ choice of $s$ in the proof of Theorem~\resultref{thm:main-structural}, the construction preserves this packing in some output subfamily of at most $C_{d,\rho}j$ sets and bounds every output by the same size. The construction takes $2^{\rho j}|I|^{\Oh_d(1)}$ time. For $j<s$, the same proof uses {\tt LocalPacking} to find the preferred $j$-packing directly.

We run the construction for $1\le j\le\min\{k,|\mathcal A|\}$ and include the empty subfamily for $j=0$. Let $j^\star$ be the cardinality of a packing of maximum weight subject to the budget $k$. The preferred $j^\star$-packing has that same weight, so one output contains a budget-optimal packing. Since $j\le k$ in every run and there are at most $|\mathcal A|+1$ runs, the claimed size and time bounds follow.
\end{proof}

When $d\le2$, exact optimization with rational weights is polynomial-time solvable. Each pair is an edge on the universe and each singleton is an edge to its own private vertex. The $j$-packings are precisely the $j$-edge matchings of this weighted graph. If the graph has $v$ vertices and $2j\le v$, we add $v-2j$ independent vertices adjacent to every original vertex by edges of weight zero. A perfect matching uses exactly $j$ original edges, and every $j$-edge matching extends to a perfect one of the same weight. The weighted perfect-matching algorithm~\cite{Packing-Edmonds} and an enumeration of $j\le k$ therefore give the optimum. The weighted downward-closure argument gives the same conclusion for coverage.

\subsection{Finding a maximum-weight packing on a sparse family}
\ifpackingcompact
In Lemma~\resultref{lem:packing-address}, we partition the candidate sets into blocks and enumerate how many sets the packing takes from each block. Suppose that all sets in a block $C$ have the same weight $v_C$. If the packing takes $t_C$ sets from $C$, this block contributes exactly $t_Cv_C$ to its weight.
\else
Suppose that we group the candidate sets by weight and enumerate how many sets the packing takes from each group. If a group $C$ has weight $v_C$ per set and contributes $t_C$ sets, it contributes exactly $t_Cv_C$ to the weight of the packing.
\fi
Thus the counts determine the total weight before we call SAT. The formula tests whether a packing realizes those counts.

\begin{theorem}\label{thm:weighted-algorithm}
Assume \quantSAT\ and fix $d\ge1$. Given a family of sets of size at most $d$ with nonnegative set weights and a budget $k$, the following guarantees hold.
\begin{enumerate}[label=\textup{(\roman*)}]
\item For integer weights in $\{0,\ldots,W\}$ with $W$ fixed, a deterministic algorithm finds a maximum-weight packing of at most $k$ sets in time $2^{\Oh_{d,W}(\packingtime(k))}|I|^{\Oh_{d,W}(1)}$.
\item For binary rational weights and fixed $0<\eps<1$, a deterministic algorithm finds a packing of at most $k$ sets of weight at least $(1-\eps)$ times the optimum in time $2^{\Oh_{d,\eps}(\packingtime(k))}|I|^{\Oh_{d,\eps}(1)}$.
\end{enumerate}
Both bounds also hold with the universe size $n$ in place of $k$.
\end{theorem}
\begin{proof}
We include the empty packing and consider each cardinality $1\le j\le\min\{k,n,|\mathcal A|\}$. For $d\le2$ we use weighted matching as in the preceding subsection. For $d\ge3$ we use the construction in the proof of Theorem~\resultref{thm:main-structural} with target $j$ and the sparsification parameter of Theorem~\resultref{thm:packing-algorithm}, handling bounded $j$ directly. Whenever a $j$-packing exists, some output subfamily contains a maximum-weight $j$-packing. Fix one output subfamily with $m\ge j$ candidates.

\emph{Fixed-range weights.}
We group sets of equal weight into a \emph{weight class}, obtaining at most $W+1$ classes.
\ifpackingcompact
Within each class we form blocks of the size $B$ used in Lemma~\resultref{lem:packing-address}. For every block-count vector $(t_C)_C$ with $\sum_C t_C=j$, we compute its value $\sum_C t_Cv_C$ and test feasibility using the formula of that lemma. Its slots select $t_C$ sets from each block $C$, and its conflict clauses ensure that all selected sets are disjoint.
\else
For each class $C$ of weight $v_C$, we try every count $t_C$ between zero and $\min\{j,|C|\}$, keeping the vectors with $\sum_C t_C=j$. We compute the value $\sum_C t_Cv_C$ of each vector. To test feasibility, we use the exact-cardinality formula following Lemma~\resultref{lem:cardinality} on the selection bits of each class and the disjointness clauses of Lemma~\resultref{lem:encoding}.
\fi
Every satisfying assignment gives a $j$-packing of the computed value, and every $j$-packing realizes one of the tested vectors. We keep a packing from a feasible vector of greatest value, if one exists.

\emph{Rational weights.}
Fix a rational $0<\gamma\le\eps/2$ and let $b\coloneqq1-\gamma$. We try each positive candidate weight $u$ as the largest weight of a set in the desired packing. In the trial for $u$, we discard candidates heavier than $u$ and round the remaining weights as follows.
\begin{itemize}
\item A weight below $\gamma u/j$ is rounded to zero.
\item Every other weight $w$ is rounded down to the largest value $ub^a\le w$ with $a$ a nonnegative integer.
\end{itemize}
The second rule retains at least $bw$. Indeed, if $a>0$, then $ub^{a-1}>w$, and if $a=0$, then $w=u$. Since $w\ge\gamma u/j$ in this rule, the exponent $a$ is at most $\lceil\log_{1/b}(j/\gamma)\rceil$. Including zero, we therefore have at most $2+\lceil\log_{1/b}(j/\gamma)\rceil=\Oh_\eps(\lam(j))$ classes. For fixed $\gamma$, their values have polynomial binary length. Grouping by rounded weight, we use the same count-vector procedure to find a $j$-packing of maximum rounded weight in this trial whenever one exists.

Suppose the budget optimum is positive. Some sparse subfamily retains a budget-optimal packing $P$ at cardinality $j\coloneqq|P|$. In the trial $u=\max_{A\in P}w(A)$, every member of $P$ is present. The members rounded to zero have total weight at most $j(\gamma u/j)=\gamma u$. Writing $\widehat w$ for the rounded weight and $P'$ for the maximizer returned in this trial, we obtain
\[
 w(P')\ge\widehat w(P')\ge\widehat w(P)
 \ge (1-\gamma)(w(P)-\gamma u)
 \ge (1-\gamma)^2w(P)
 \ge (1-\eps)w(P).
\]
The last two inequalities use $u\le w(P)$ and $2\gamma\le\eps$. We return a packing of greatest original weight over all trials, subfamilies, and cardinalities, including the empty packing for the case of optimum zero.

\emph{Running time.}
Let $h$ be the number of nonempty classes.
\ifpackingcompact
Forming blocks separately within the classes gives at most $\lceil m/B\rceil+h$ blocks, since only the last block of each class can be short. Compared with Lemma~\resultref{lem:packing-address}, the extra counts multiply the enumeration bound by at most $(j+1)^h$. The block size is still at most $B$, so the address length, number of SAT variables, and clause width retain the bounds of that lemma.
\else
We test at most $(j+1)^h$ count vectors. The classes partition the candidates, so their counters together have $\Oh(\sum_C|C|)=\Oh(m)$ variables and clauses. The formula retains the linear size bound of Lemma~\resultref{lem:encoding}.
\fi
For fixed $W$, the enumeration factor $(j+1)^h$ is polynomial in $j$. For rational weights it is $2^{\Oh_\eps(\lam(j)^2)}$, which is within the bound of Theorem~\resultref{thm:packing-algorithm}. There are at most $m$ choices for $u$. Finally, $j\le k$ and $j\le n$, giving both parameterizations.
\end{proof}

\subsection{Sparsifying the original covering instance}
We now construct subfamilies of the original input family $\mathcal A$. For each piece $B$ in the downward closure $\mathcal D$, we have recorded one input set $A(B)$ containing it. We sparsify the family of pieces and replace each retained piece by its recorded set.

\begin{corollary}\label{cor:covering-structural}
Fix $d\ge1$ and $\rho>0$. Given a family $\mathcal A$ of sets of size at most $d$, nonnegative binary rational element weights, and a budget $k\ge0$, a deterministic algorithm enumerates subfamilies of $\mathcal A$ in time $2^{\rho k}|I|^{\Oh_d(1)}$ with the following guarantees.
\begin{enumerate}[label=\textup{(\roman*)}]
\item Each output subfamily contains at most $C_{d,\rho}k$ input sets.
\item Some output subfamily contains at most $k$ sets whose union has maximum weight among all choices of at most $k$ sets from $\mathcal A$.
\end{enumerate}
In particular, $U$ can be covered by at most $k$ input sets if and only if some output subfamily contains such a cover when all elements have unit weight.
\end{corollary}
\begin{proof}
We give each piece $B\in\mathcal D$ weight $u(B)\coloneqq\sum_{x\in B}u(x)$. For $d\ge2$, Corollary~\resultref{cor:weighted-structural} enumerates subfamilies $\mathcal F$ of pieces, each of size at most $C_{d,\rho}k$. For each $\mathcal F$ we output $\{A(B):B\in\mathcal F\}$. Two pieces may have the same recorded set, so this output has at most $|\mathcal F|$ members. Since $|\mathcal D|\le(2^d-1)|\mathcal A|$, constructing the pieces and mapping them back preserves the time bound.

Some enumerated $\mathcal F$ contains a maximum-weight packing $P$ of at most $k$ pieces. By the downward-closure argument, its weight equals the optimum coverage value on $\mathcal A$. The sets $A(B)$ for $B\in P$ cover every element of $\bigcup P$. Since element weights are nonnegative, these at most $k$ input sets attain the optimum. For $d=1$, we directly output the $\min\{k,q\}$ heaviest available singletons, where $q$ is the number of distinct available singletons. With unit weights, attaining $|U|$ is equivalent to covering $U$.
\end{proof}

\begin{corollary}\label{thm:covering-algorithm}
Assume \quantSAT\ and fix $d\ge1$. For element-weighted \MC\ on sets of size at most $d$ with budget $k$, the following guarantees hold.
\begin{enumerate}[label=\textup{(\roman*)}]
\item For integer element weights in $\{0,\ldots,W\}$ with $W$ fixed, a deterministic algorithm finds an optimum solution in time $2^{\Oh_{d,W}(\packingtime(k))}|I|^{\Oh_{d,W}(1)}$.
\item For nonnegative binary rational element weights and fixed $0<\eps<1$, a deterministic algorithm finds a solution of value at least $(1-\eps)$ times the optimum in time $2^{\Oh_{d,\eps}(\packingtime(k))}|I|^{\Oh_{d,\eps}(1)}$.
\end{enumerate}
\end{corollary}
\begin{proof}
We apply Theorem~\resultref{thm:weighted-algorithm} to $\mathcal D$ with piece weights $u(B)$ and budget $k$. For integer element weights at most $W$, every piece has integer weight at most $dW$, so the exact algorithm applies. For rational weights we use the approximation algorithm. In both cases the packing optimum equals the coverage optimum, and the recorded sets of the returned packing cover at least its weight. Constructing the weighted pieces takes polynomial time for fixed $d$.
\end{proof}

\begin{corollary}\label{cor:covering-universe}
On an $n$-element universe, the guarantees of Theorem~\resultref{thm:unweighted-covering} and Corollary~\resultref{thm:covering-algorithm} hold with $n$ in place of $k$. Under \quantSAT, a minimum {\sc $d$-Set Cover} of cardinality $k^\star$ can be found in time $2^{\Oh_d(\packingtime(k^\star))}|I|^{\Oh_d(1)}$ whenever a cover exists.
\end{corollary}
\begin{proof}
Given a coverage solution, we retain one of its sets for each element of its union. The retained sets have the same union and there are at most $n$ of them. We may therefore cap the budget at $n$ in both algorithms.

For minimum {\sc $d$-Set Cover}, we first check whether $\bigcup\mathcal A=U$ and report infeasibility if the check fails. Otherwise we run Theorem~\resultref{thm:unweighted-covering} with budgets $0,1,\ldots$ until it returns a cover. The first such budget is $k^\star$, so the returned cover is minimum. All $k^\star+1\le n+1$ calls use budgets at most $k^\star$, giving the stated time bound.
\end{proof}

Theorem~\resultref{thm:main-algorithmic} follows from Theorems~\resultref{thm:packing-algorithm}, \resultref{thm:unweighted-covering}, and \resultref{thm:weighted-algorithm}, together with Corollary~\resultref{thm:covering-algorithm}.
Their universe-size consequences are Corollaries~\resultref{cor:packing-universe} and \resultref{cor:covering-universe}, together with the last assertion of Theorem~\resultref{thm:weighted-algorithm}.

\section{Edge Dominating Set and Minimum Maximal Matching}\label{sec:edge-domination}
In {\sc Minimum Maximal Matching}, we seek a smallest family $M$ of pairwise disjoint edges such that every edge of $G$ has an endpoint in $V(M)$. This problem combines the two requirements studied in this paper. The edges of $M$ form a packing, and their endpoints form a vertex cover. Indeed, a matching is \emph{maximal} precisely when no edge has two unmatched endpoints. In {\sc Edge Dominating Set}, we seek a smallest family of edges whose endpoints cover every edge of $G$, and the chosen edges may share endpoints.

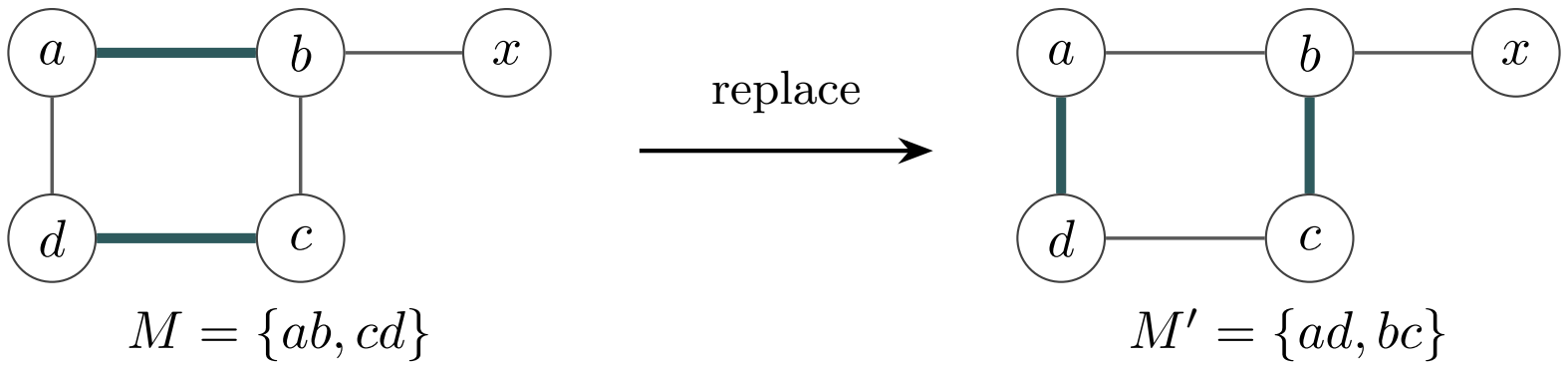
\begin{figure}[htbp]
\centering
\begin{tikzpicture}[x=1cm,y=1cm,font=\small,
  vert/.style={circle,draw=black!75,fill=white,minimum size=5.8mm,inner sep=0pt},
  edge/.style={draw=black!65,line width=.65pt},
  chosen/.style={draw=citationteal!80!black,line width=1.9pt}]
  \foreach \dx/\id in {0/L,6.7/R}{
    \begin{scope}[xshift=\dx cm]
      \node[vert] (\id a) at (0,1.23) {$a$};
      \node[vert] (\id b) at (1.65,1.23) {$b$};
      \node[vert] (\id c) at (1.65,0) {$c$};
      \node[vert] (\id d) at (0,0) {$d$};
      \node[vert] (\id x) at (3.02,1.23) {$x$};
      \draw[edge] (\id d)--(\id a)--(\id b)--(\id c)--(\id d)--cycle (\id b)--(\id x);
    \end{scope}
  }
  \draw[chosen] (La)--(Lb) (Ld)--(Lc);
  \draw[chosen] (Ra)--(Rd) (Rb)--(Rc);
  \node at (1.51,-.64) {$M=\{ab,cd\}$};
  \node at (8.21,-.64) {$M'=\{ad,bc\}$};
  \draw[-{Stealth},line width=.8pt] (3.90,.58)--(5.85,.58)
    node[midway,above=3pt,font=\footnotesize]{replace};
\end{tikzpicture}
\caption{Two matchings of the same graph. The thick edges form the matching in each panel. Both match exactly $\{a,b,c,d\}$, so both dominate $bx$ through $b$, even though $x$ is unmatched.}
\label{fig:endpoints}
\end{figure}

The covering condition lets us use the canonical replacement from Section~\ref{sec:canonical}. If we replace part of a maximal matching by a matching on exactly the same vertices, the resulting matching has the same endpoint set. It therefore still covers every edge through one of its endpoints, including edges outside the retained family. Figure~\ref{fig:endpoints} illustrates this replacement.

Every maximal matching is an \emph{edge dominating set}. For the converse direction, we use the following result of Yannakakis and Gavril~\cite{Packing-YG}, stated in this form by Manlove~\cite{Packing-Manlove}.

\begin{lemma}\label{lem:edge-equivalence}
Given a graph $G$ and an edge dominating set $D$ of $G$, one can find in polynomial time a maximal matching $M$ of $G$ with $|M|\le |D|$.
\end{lemma}

\subsection{Sparsifying the candidate edges of a maximal matching}\label{sec:edge-candidates}
Fix integers $2\le s\le k$. We first branch on vertices of degree at least $s$. At a surviving leaf, we have a set $F$ of vertices that must be matched and at most $2ks$ edges outside $F$. We keep all these edges. It remains to reduce the choices for matching edges that touch $F$.

\paragraph{Branching on high-degree vertices.}
If $k\ge\lfloor |V(G)|/2\rfloor$, a greedy maximal matching already meets the budget. Otherwise we start with $F=\emptyset$. Whenever a vertex $v$ has degree at least $s$ in $G-F$, we branch. One branch adds $v$ to $F$, and the other adds all its neighbors in $G-F$ to $F$. If a maximal matching leaves $v$ unmatched, it matches every neighbor of $v$. Thus, for every solution, some branch keeps $F$ within its matched vertices.

We discard a branch as soon as $|F|>2k$. Each surviving path has length at most $2k$, and at most $\lfloor 2k/s\rfloor$ steps add a neighborhood. With a fixed rule for choosing $v$, a path is determined by its length and the positions of these steps. The binomial bound therefore gives $2^{\Oh(k\log s/s)}|G|^{\Oh(1)}$ total branching time, including the discarded children.

At a leaf, let $E_0\coloneqq E(G-F)$. Every remaining vertex has degree less than $s$ in $G-F$. The endpoints of a solution must cover $E_0$, so we discard the leaf if $|E_0|>2ks$. Once all vertices of $F$ are matched, only the edges of $E_0$ still need to be tested for coverage.

\paragraph{Reducing the number of possible partners.}
Let $R\coloneqq V(E_0)$. Every vertex outside $F\cup R$ has all its neighbors in $F$. For each $f\in F$, we introduce a distinct new vertex $p_f$ whose only neighbor is $f$. We call $p_f$ the \emph{private leaf} of $f$. We obtain $H$ from $G[F\cup R]$ by adding these $|F|$ vertices and their edges $fp_f$. Thus $E(H-F)=E_0$. Since $|R|\le 2|E_0|\le 4ks$, $|F|\le 2k$, and $s\ge2$, we have $|V(H)|=|F|+|R|+|F|\le 4k+4ks\le 6ks$.

Suppose a maximal matching of $G$ saturates $F$. We keep its edges inside $F\cup R$. Whenever it pairs $f\in F$ with a vertex outside $F\cup R$, we pair $f$ with $p_f$ in $H$. The resulting matching has the same size and matches the same vertices of $F\cup R$. Its endpoints cover $E_0$ and include $F$, so it is maximal in $H$.

Conversely, any maximal matching of $H$ saturates $F$, since leaving $f$ unmatched would leave both endpoints of $fp_f$ unmatched. For each selected edge $fp_f$, we take any edge from the original adjacency list of $f$ in $G$. Such an edge exists because the branching rule only adds vertices incident with an edge. These replacements may meet, but together with the retained edges they give an edge dominating set of $G$. Its endpoints include $F$ and all previously matched vertices of $R$, and hence cover every edge of $G$. By Lemma~\resultref{lem:edge-equivalence}, we obtain a maximal matching of $G$ of at most the same size in polynomial time.

\begin{figure}[htbp]
\centering
\begin{tikzpicture}[font=\small,
  vertex/.style={circle,draw=black!70,fill=white,inner sep=0pt,minimum size=6mm},
  forced/.style={vertex,fill=black!12,thick},
  residual/.style={draw=citationteal!85!black,densely dashed,line width=1.25pt}]
  \foreach \shift/\id in {0/L,6/R}{
    \begin{scope}[xshift=\shift cm]
      \node[vertex] (\id pf) at (0,1.4) {$p_f$};
      \node[vertex] (\id pg) at (2,1.4) {$p_g$};
      \node[forced] (\id f) at (0,.35) {$f$};
      \node[forced] (\id g) at (2,.35) {$g$};
      \node[vertex] (\id x) at (0,-.7) {$x$};
      \node[vertex] (\id y) at (2,-.7) {$y$};
      \draw[residual] (\id x)--(\id y);
      \draw[thick] (\id f)--(\id x) (\id g)--(\id pg);
    \end{scope}
  }
  \draw[thick] (Lpf)--(Lf)--(Lg)--(Ly);
  \node at (1,2) {Reduced graph $H$};
  \node at (7,2) {Candidate family $S\cup E_0$};
  \draw[-{Stealth}] (2.65,.35)--(5.35,.35);
  \ifpackingcompact
  \node[anchor=east] at (2,-1.65) {Selected edges};
  \node[anchor=east] at (2,-2.90) {Active buckets};
  \foreach \xx/\edge/\first/\second in {3.65/fx/f/x,6.55/gp_g/g/p_g}{
    \node[draw,rounded corners=2pt,minimum width=1.25cm] (slot) at (\xx,-1.65) {$\edge$};
    \foreach \off/\endpoint in {-.51/\first,.51/\second}{
      \node[draw,minimum width=.83cm,minimum height=.50cm] (bucket) at ({\xx+\off},-2.90) {$\endpoint$};
      \draw[-{Stealth[length=1.45mm]},black!65] (slot.south)--(bucket.north);
    }
  }
  \fi
\end{tikzpicture}
\caption{The shaded vertices form $F=\{f,g\}$, and $R=\{x,y\}$. On the left, the solid edges form $E_F$ and the dashed edge $xy$ forms $E_0$. On the right, for the choice $S=\{fx,gp_g\}$, we put $xy$ back. The matching $\{fx,gp_g\}$ saturates $F$ and covers $xy$ through $x$, so it is maximal in $H$.}
\label{fig:edge-candidates}
\end{figure}
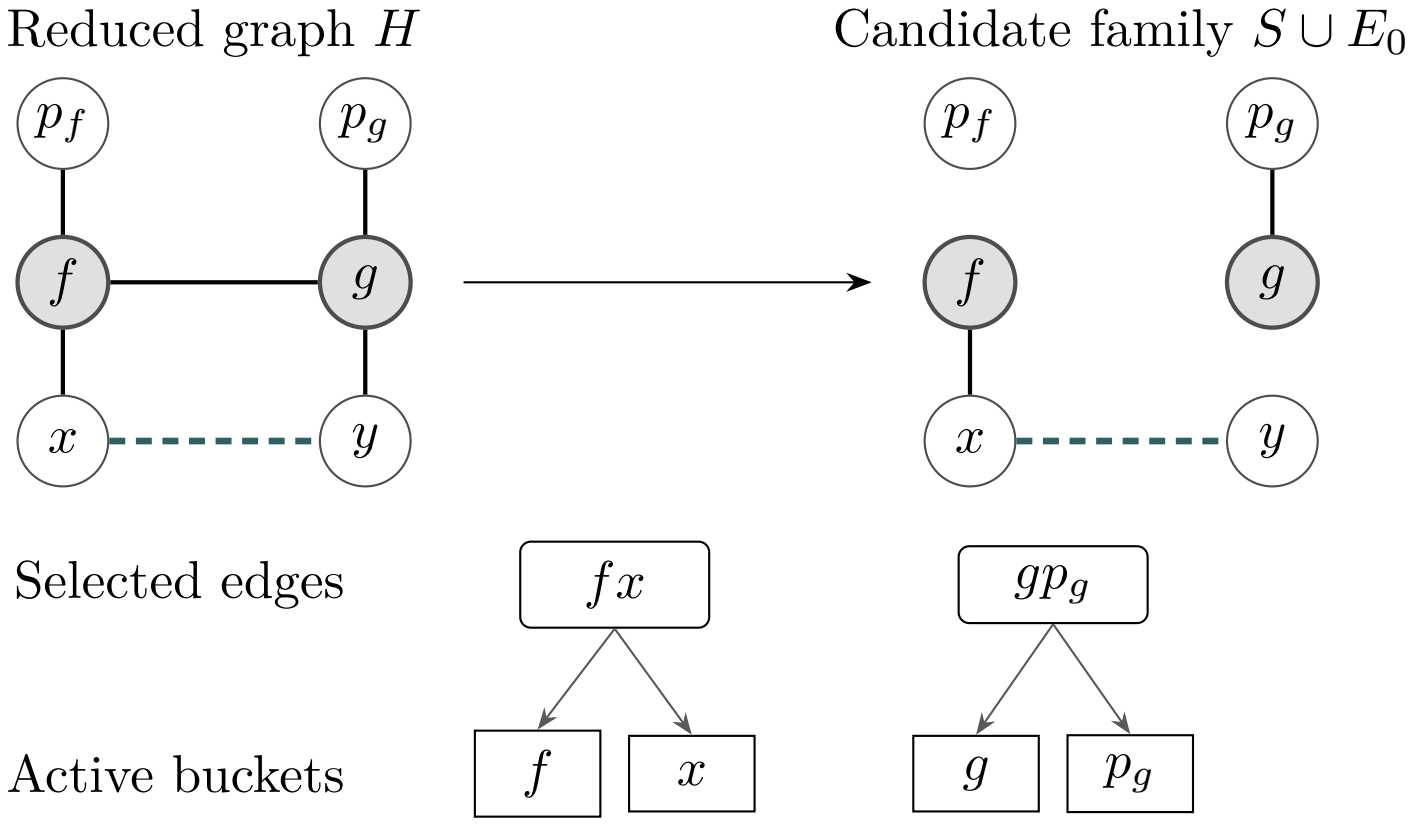

Let $E_F\coloneqq E(H)\setminus E_0$. These are the edges inside $F$, the edges from $F$ to $R$, and the private edges $fp_f$. We sparsify $E_F$ and put $E_0$ back into every candidate family, as in Figure~\ref{fig:edge-candidates}.

\begin{lemma}\label{lem:edge-candidates}
Let $2\le s\le k$, let $H$ be a graph on at most $6ks$ vertices, and let $F\subseteq V(H)$ have size at most $2k$. Write $E_0\coloneqq E(H-F)$ and $E_F\coloneqq E(H)\setminus E_0$, and suppose $|E_0|\le 2ks$. In time $2^{\Oh(k\log s/s)}|H|^{\Oh(1)}$, a deterministic algorithm enumerates families $S_1,\ldots,S_t\subseteq E_F$ with the following properties.
\begin{enumerate}[label=\textup{(\roman*)}]
\item Each $S_i$ has $\Oh(ks^2)$ edges.
\item For every matching $Q\subseteq E_F$ of size at most $k$, some $S_i$ contains a matching $P$ with $V(P)=V(Q)$.
\end{enumerate}
Consequently, the families $C_i\coloneqq S_i\cup E_0$ each have $\Oh(ks^2)$ edges. If $H$ has a maximal matching of size at most $k$ saturating $F$, some $C_i$ contains such a matching.
\end{lemma}
\begin{proof}
\emph{Enumerating the endpoints.}
Fix an order on $E_F$ and let $r\coloneqq\lfloor k/s\rfloor$. Consider a matching of $j\le r$ edges in $E_F$. Every edge touches $F$, so we can designate one endpoint in $F$ on each edge. These $j$ vertices form a set $A\subseteq F$. Their partners form a set $B\subseteq V(H)\setminus A$ of size $j$. A partner may itself belong to $F$. At a branching leaf, $B\cap R$ is exactly the set of vertices of $R$ matched by these $j$ edges.

For each $0\le j\le r$, we enumerate all such pairs $(A,B)$. On $A\cup B$, the dynamic program of Lemma~\resultref{lem:same-union} finds the lexicographically first matching in $E_F$ with exactly these endpoints, if one exists. Let $\mathcal L_j$ be the list of distinct matchings so obtained. In particular, $\mathcal L_0$ contains the empty matching.

\emph{Constructing the sparse families.}
For $j<r$, we take each row of $\mathcal L_j$ as one family $S$. For $j=r$, we apply the frequency lemma. Since $r\ge k/(2s)$, the number of rows satisfies
\[
 |\mathcal L_r|\le\binom{2k}{r}\binom{6ks}{r}
 \le \left(\frac{2ek}{r}\cdot\frac{6eks}{r}\right)^r
 \le (48e^2s^3)^r.
\]
If $\mathcal L_r$ is nonempty, Lemma~\resultref{lem:frequency} with $D\coloneqq\lceil48e^2s^3\rceil$ gives the remaining families $S$, each with at most $rD$ edges. Thus each $S_i$ has at most $rD=\Oh(ks^2)$ edges, and adjoining $E_0$ adds at most $2ks$ edges.

\emph{Preserving the matching.}
Fix a matching $Q\subseteq E_F$ of size at most $k$, and let $P$ be the first matching in $E_F$ on $V(Q)$. If $|P|<r$, then $P$ itself is a row of $\mathcal L_{|P|}$. Otherwise, consider any $r$-edge subset $T$ of $P$. Any earlier matching on $V(T)$ is disjoint from $P\setminus T$. Replacing $T$ by such a matching would give an earlier matching on $V(Q)$. Hence $T$ is first on its endpoints and belongs to $\mathcal L_r$. Since this holds for every $T\in\binom{P}{r}$, Lemma~\resultref{lem:frequency} puts all of $P$ in a single family $S$.

Now let $M$ be a maximal matching of size at most $k$ saturating $F$, and take $Q\coloneqq M\cap E_F$. By (ii), some $S_i$ contains a matching $P$ on $V(Q)$. Hence $C_i$ contains $P\cup(M\cap E_0)$. This is a matching with exactly the endpoints of $M$, so it saturates $F$ and is maximal in $H$.

For each $j\le r$, the number of endpoint pairs is at most $\binom{2k}{r}\binom{6ks}{r}$, and the dynamic program takes $2^{\Oh(j)}|H|^{\Oh(1)}$ time per pair. The frequency step takes $2^{\Oh(r)}(|H|+r|\mathcal L_r|)^{\Oh(1)}$ time. Since $r\le k/s$, the total time is $2^{\Oh(k\log s/s)}|H|^{\Oh(1)}$.
\end{proof}

\subsection{Testing maximality and finding a minimum maximal matching}\label{sec:edge-algorithm}
Fix a branch of Section~\ref{sec:edge-candidates} and a candidate family $C_i=S_i\cup E_0$ from Lemma~\resultref{lem:edge-candidates}. We seek a matching of at most $k$ edges from $C_i$ that is maximal in $H$. We require the matching to saturate $F$ and to match at least one endpoint of each edge in $E_0$. Every edge outside $E_0$ already has an endpoint in $F$.

\ifpackingcompact
\begin{corollary}\label{cor:edge-formulas}
Let $L\coloneqq\lam(k)$ and $h\coloneqq\et(k)$. Given a simple undirected graph $G$ and a budget $k\ge 1$, a deterministic algorithm enumerates at most $2^{\Oh(kh/\sqrt L)}$ CNF formulas in total time $2^{\Oh(kh/\sqrt L)}|G|^{\Oh(1)}$ with the following guarantees.
\begin{enumerate}[label=\textup{(\roman*)}]
\item Each formula has $\Oh(kh)$ variables, width $\Oh(h)$, and polynomially many clauses in $k$.
\item Some formula is satisfiable if and only if $G$ has a maximal matching of at most $k$ edges. From a satisfying assignment we can obtain such a matching in polynomial time.
\end{enumerate}
\end{corollary}
\begin{proof}
For bounded $k$, we test all matchings of at most $k$ edges directly and output a constant formula, storing a solution if one exists. Otherwise, we take $s\coloneqq\lceil\sqrt L\rceil$ in Section~\ref{sec:edge-candidates}. If the greedy test finds a solution, we store it and output a true formula. At a surviving leaf, fix the graph $H$, its forced vertices $F$, and a family $C\coloneqq C_i$. We have $|V(H)|=\Oh(k\sqrt L)$ and $|C|=\Oh(kL)$. An empty graph gives a true formula with the empty matching.

\emph{Selecting the edges.}
Let $m\coloneqq|C|$. For $m>0$, we form the blocks from the proof of Lemma~\resultref{lem:packing-address} using the budget $k$. For each $0\le j\le\min\{k,m\}$, we enumerate count vectors of sum $j$ and provide exactly $j$ edge slots. This also covers $m<k$, and $j=0$ requires no slots. Since $m=\Oh(kL)$, there are at most $\lceil k/L^2\rceil$ blocks of size $\Oh(L^3)$, and each slot uses $\Oh(h)$ address bits. As in that lemma, we forbid invalid addresses and pairs of addresses that select intersecting edges. Thus the $j$ slots name $j$ disjoint edges. To test maximality in $H$, we now encode which vertices these edges match.

\emph{Naming the matched vertices.}
We apply the deterministic two-choice placement construction of Kundu et al.~\cite[Lemmas~6.14 and~6.16]{Packing-XA1} to $V(H)$ with capacity $2k$. This construction enumerates maps assigning each vertex two allowed buckets among $\Oh(k)$. For every subset $X$ of at most $2k$ vertices, some map allows all vertices of $X$ to be placed injectively into their allowed buckets. For $|V(H)|=\Oh(kL^{1/2})$ the total enumeration time is $2^{\Oh(L^3+k/L)}k^{\Oh(1)}$. For $|V(H)|>2k$ the construction uses $\Theta(k)$ buckets. If $|V(H)|\le 2k$, one private bucket per vertex gives the same guarantees with one allowed bucket. For each map we split long bucket lists into parts of size at most $\max\{1,\lceil2|V(H)|/q\rceil\}$, where $q$ is the number of original buckets. This adds at most $q$ buckets, preserves every injective placement, and leaves each vertex in at most two lists. Each list now has size $\Oh(1+s)$.

Each new bucket has an activity bit and a binary address for one vertex of its list. An active bucket must use a legal address. One clause conditioned on activity forbids each invalid address. Let $P_v$ be the disjunction of the at most two terms asserting that a bucket for $v$ is active and its address names $v$. Each term is a conjunction of $\Oh(h)$ literals. Let $q'$ denote the number of buckets after splitting. If $q'<2j$, we skip this map for this count vector, since the $2j$ endpoints cannot occupy distinct buckets. Otherwise Lemma~\resultref{lem:cardinality} gives a 3-CNF of size $\Oh(k)$ that allows at most $2j$ active buckets. The remaining requirements are as follows.
\begin{enumerate}
\item For each edge slot and each of its legal addresses naming $uv$, selecting that address implies both $P_u$ and $P_v$.
\item We impose $P_f$ for every $f\in F$, and $P_u\vee P_v$ for every $uv\in E_0$.
\end{enumerate}
For the first requirement the antecedent is a conjunction of $\Oh(h)$ address literals. Its negation is one disjunction. Appending one literal from each term of $P_u$, in all possible ways, expresses the implication in CNF, and we do the same for $P_v$. Each resulting clause has width $\Oh(h)$, and there are $\Oh(h^2)$ clauses per implication. In the second requirement there are at most four terms, giving $\Oh(h^4)$ clauses of width at most four per test. Neither expansion needs new variables.

A satisfying assignment names $j$ disjoint edges. Each of their $2j$ distinct endpoints must be represented by an active bucket. As at most $2j$ buckets are active and each names one vertex, the represented vertices are exactly the matching endpoints. Figure~\ref{fig:edge-candidates} shows this for $j=2$. The slots select $fx$ and $gp_g$, so the four active buckets must name $f,x,g,p_g$. In particular, $P_x$ holds and the edge $xy\in E_0$ passes its coverage test. In general, the second requirement makes the matching endpoints cover $H$. Conversely a supported maximal matching of size $j$ saturates $F$ and covers $E_0$. Its endpoints have an injective placement under some map, so the slots and buckets can be set to satisfy all requirements. The private-leaf construction in Section~\ref{sec:edge-candidates} converts this matching to one of at most the same size that is maximal in $G$.

\emph{Number and size of the formulas.}
For a fixed leaf and family, the edge slots and endpoint buckets together use $\Oh(kh)$ variables. The largest clauses have width $\Oh(h)$, and the number of clauses is polynomial in $k$. The branching paths and candidate families of Section~\ref{sec:edge-candidates} have $2^{\Oh((k/s)\log s)}$ choices in total. The paths are encoded by their branch positions and the families by the rows and restrictions in Lemma~\resultref{lem:edge-candidates}. The edge-block counts have $2^{\Oh(k/L)}$ choices, and the endpoint maps have $2^{\Oh(L^3+k/L)}$ choices. Since $\log s=\Oh(h)$ and $L^3=\Oh(k/L)$ for sufficiently large $k$, their product is $2^{\Oh(kh/\sqrt L)}$. The deterministic enumeration bounds above give the claimed construction time.
\end{proof}
\else
\begin{corollary}\label{cor:edge-formulas}
For $2\le s\le k$, a deterministic algorithm constructs from $(G,k)$ a list of 3-CNF formulas in total time $2^{\Oh(k\log s/s)}|G|^{\Oh(1)}$. Each formula has $\Oh(ks^2)$ variables and clauses. Some formula is satisfiable if and only if $G$ has a maximal matching of at most $k$ edges. From a satisfying assignment we can obtain such a matching in polynomial time.
\end{corollary}
\begin{proof}
If a greedy matching settles the instance as above, we store it and output a true formula. Otherwise, at each surviving leaf we use the families $C_i=S_i\cup E_0$ from Lemma~\resultref{lem:edge-candidates}. For each $C_i$ we build one formula with a selection bit for each of its edges. We impose three conditions.
\begin{enumerate}[label=\textup{(\roman*)}]
\item The selected edges form a matching of size at most $k$.
\item Every vertex of $F$ is matched.
\item Every edge of $E_0$ has a matched endpoint.
\end{enumerate}
For (i), we use the disjointness constraints of Lemma~\resultref{lem:encoding} and the cardinality bound of Lemma~\resultref{lem:cardinality}. For each vertex $v$, let $y_v$ be the disjunction of its incident selection bits, with value zero for an empty list. Conditions (ii) and (iii) require $y_f$ for each $f\in F$ and $y_u\vee y_v$ for each $uv\in E_0$. Together they say that the matching endpoints cover $H$. Lemma~\resultref{lem:edge-candidates} and the two directions of the private-leaf construction give the equivalence and the conversion back to $G$.

Each candidate edge occurs in two incidence lists, and there are at most $2ks$ residual edge tests. The circuit encoding of Kundu et al.~\cite[Lemma~4.7]{Packing-XA1} therefore gives $\Oh(ks^2)$ variables and clauses per formula. The branching and candidate enumeration both fit the stated running time.
\end{proof}

\fi

We now apply \quantSAT\ to the formulas of Corollary~\resultref{cor:edge-formulas} to obtain the algorithm stated in Theorem~\resultref{thm:edge-domination}.
\begin{theorem}\label{thm:edge-algorithm}
Assume \quantSAT. Given a simple undirected graph $G$ and a budget $k$, a deterministic algorithm finds a maximal matching of at most $k$ edges or correctly reports that no edge dominating set of size at most $k$ exists. Its running time is
\ifpackingcompact
$2^{\Oh(k\et(k)^4/\sqrt{\lam(k)})}|G|^{\Oh(1)}$.
\else
$2^{\Oh(k\et(k)^{2/3}/\lam(k)^{1/6})}|G|^{\Oh(1)}$.
\fi
If $k^\star$ is the minimum size of a maximal matching in $G$, the algorithm finds both a minimum maximal matching and a minimum edge dominating set within the same time bound with $k^\star$ in place of $k$. The bound also holds with $n\coloneqq |V(G)|$ in place of $k$.
\end{theorem}
\ifpackingcompact\else
\begin{proof}
By Corollary~\resultref{cor:edge-formulas}, each formula has $\Oh(ks^2)$ clauses. Applying the clause bound at width three gives total exponent $\Oh(k\log(s)/s+ks^2/\sqrt{\lam(k)})$. With $s\coloneqq\lceil\lam(k)^{1/6}\et(k)^{1/3}\rceil$ both terms are $\Oh(k\et(k)^{2/3}/\lam(k)^{1/6})=\Oh(S_3(k))$. We treat bounded $k$ directly. 

For optimization, we test budgets $0,1,\ldots$ in order and stop at the first feasible budget $k^\star$. By Lemma~\resultref{lem:edge-equivalence}, the maximal matching returned at this budget is also a minimum edge dominating set. We make $k^\star+1$ calls, each with budget at most $k^\star$. Since $k^\star\le\lfloor n/2\rfloor$, the number of calls contributes only a polynomial factor, and the bound in $n$ follows as well.
\end{proof}

\fi

\ifpackingcompact
\begin{proof}
The case $k=0$ is decided by testing whether $G$ has any edges. Otherwise let $L\coloneqq\lam(k)$ and $h\coloneqq\et(k)$. By Corollary~\resultref{cor:edge-formulas}, we test at most $2^{\Oh(kh/\sqrt L)}$ formulas. Each has $\Oh(kh)$ variables, width $\Oh(h)$, and polynomial length. The variable bound in \quantSAT\ gives an exponent of $\Oh(h^2\cdot(kh/\sqrt L)\cdot h)=\Oh(kh^4/\sqrt L)$ per test, by the calculation in Theorem~\resultref{thm:packing-algorithm}. This also bounds the exponent after enumeration. A satisfying assignment yields a maximal matching by the corollary and standard SAT self-reduction. If all formulas are unsatisfiable, Lemma~\resultref{lem:edge-equivalence} rules out an edge dominating set of size at most $k$.

For optimization, we test budgets $0,1,\ldots$ in order and stop at the first feasible budget $k^\star$. By Lemma~\resultref{lem:edge-equivalence}, the maximal matching returned at this budget is also a minimum edge dominating set. We make $k^\star+1$ calls, each with budget at most $k^\star$. Since $k^\star\le\lfloor n/2\rfloor$, the number of calls contributes only a polynomial factor, and the bound in $n$ follows as well.
\end{proof}
\fi

\section{Further applications and open questions}\label{sec:applications}
In Section~\ref{sec:edge-domination}, we sought a matching of at most $k$ edges whose endpoints meet every edge of the graph.
We now turn to problems where disjointness of the candidate sets already captures feasibility.
We begin with triangles and induced three-vertex paths, then show why the same approach applies to vertex-disjoint cycles of arbitrary length in tournaments.
We close with two questions about the maximum set size and the precision of the weights.

\subsection{Direct applications}
For a graph $G$, let $\mathcal T$ be the family of vertex triples that span a triangle.
A collection of $k$ vertex-disjoint triangles in $G$ is precisely a $k$-packing in $\mathcal T$.
Applying Theorem~\resultref{thm:main-structural} to this family gives the following corollary.

\begin{corollary}\label{cor:triangle-packing}
For every fixed $\rho>0$, a deterministic algorithm takes a graph $G$ and a target $k\ge 1$ and enumerates lists of at most $C_{3,\rho}k$ triangles each in total time $2^{\rho k}|G|^{\Oh(1)}$. The graph contains $k$ vertex-disjoint triangles if and only if some list contains $k$ vertex-disjoint triangles. Under \quantSAT, {\sc Triangle Packing} is solvable in deterministic time $2^{\Oh(\edgepackingtime(k))}|G|^{\Oh(1)}$.
\end{corollary}
\begin{proof}
We enumerate all vertex triples spanning three edges and apply the sparsification and algorithmic guarantees of Theorems~\resultref{thm:main-structural} and~\resultref{thm:main-algorithmic} to the resulting {\sc 3-Set Packing} instance.
\end{proof}

\begin{corollary}\label{cor:induced-p3-packing}
For {\sc Induced $P_3$-Packing}, the bounds of Corollary~\resultref{cor:triangle-packing} hold with induced three-vertex paths as candidates. The graph contains $k$ vertex-disjoint induced paths on three vertices if and only if some output list contains $k$ such paths with pairwise disjoint vertex sets.
\end{corollary}
\begin{proof}
A triple induces a $P_3$ exactly when it spans two edges. Edges between distinct selected paths are permitted, so disjointness of their triples is the only remaining condition. We apply Theorems~\resultref{thm:main-structural} and~\resultref{thm:main-algorithmic} to this family.
\end{proof}

In tournaments the prescribed objects may be directed cycles of arbitrary length. Here it suffices to keep triples.

\begin{corollary}\label{cor:tournament-cycle-packing}
For {\sc Vertex-Disjoint Cycle Packing} in tournaments, the bounds of Corollary~\resultref{cor:triangle-packing} hold with directed triangles as candidates. A tournament contains $k$ vertex-disjoint directed cycles if and only if some output list contains $k$ vertex-disjoint directed triangles.
\end{corollary}
\begin{proof}
Let $C$ be a directed cycle in a tournament, and let $v_1,\ldots,v_\ell$ be a shortest directed cycle in the subtournament on $V(C)$, in cyclic order. If $\ell\ge4$, the arc between $v_1$ and $v_3$ either closes the triangle $v_1v_2v_3v_1$ or gives the shorter cycle $v_1v_3\cdots v_\ell v_1$. Both cases contradict the choice of a shortest cycle. Thus $\ell=3$, and $V(C)$ contains a directed triangle. Choosing such a triangle inside each of $k$ vertex-disjoint cycles preserves disjointness. Conversely, every directed triangle is a cycle. We therefore apply {\sc 3-Set Packing} to the triples inducing directed triangles.
\end{proof}

\begin{corollary}\label{cor:patterns}
Fix a graph $H$ on $h\ge 1$ vertices. For every fixed $\rho>0$, lists of at most $C_{h,\rho}k$ copies of $H$ can be enumerated in time $2^{\rho k}|G|^{\Oh_H(1)}$ so that $G$ has $k$ vertex-disjoint copies if and only if one list contains such a packing. The guarantee also holds when each copy must be induced. Under \quantSAT, both problems are solvable in deterministic time $2^{\Oh_H(\patternpackingtime(k))}|G|^{\Oh_H(1)}$. The decision bound also holds with $|V(G)|$ in place of $k$.
\end{corollary}
\begin{proof}
For each of the $\binom{|V(G)|}{h}$ possible vertex sets $X$, we test whether it supports a copy of $H$ and record one such copy when it does. Since $H$ is fixed, all these tests take $|G|^{\Oh_H(1)}$ time. For induced copies we require $G[X]$ to be isomorphic to $H$. In either case, disjointness depends only on the recorded vertex sets. Theorems~\resultref{thm:main-structural} and~\resultref{thm:main-algorithmic} and Corollary~\resultref{cor:packing-universe} now apply. For $h=1$ we simply compare $|V(G)|$ with $k$ and, when possible, return $k$ vertices.
\end{proof}

The same vertex sets give a coverage application. Suppose we may choose at most $k$ overlapping copies of $H$ to maximize the total weight of the vertices in their union. Each covered vertex contributes its weight once. This is \MC\ on the recorded sets. Under \quantSAT, Theorem~\resultref{thm:unweighted-covering} and Corollary~\resultref{thm:covering-algorithm} give exact algorithms for unit weights or integer weights in a fixed range $\{0,\ldots,W\}$. For nonnegative binary rational weights and fixed $0<\eps<1$, the latter corollary gives a $(1-\eps)$-approximation.

\begin{corollary}\label{cor:perfect-triples}
{\sc Perfect Three-Dimensional Matching} with $k$ elements in each part and {\sc Exact Cover by 3-Sets} on $3k$ elements both admit the sparsification guarantee of Theorem~\resultref{thm:main-structural} for their input triples. Under \quantSAT, both problems are solvable in deterministic time $2^{\Oh(\edgepackingtime(k))}|I|^{\Oh(1)}$.
\end{corollary}
\begin{proof}
In both problems, $k$ disjoint input triples cover all $3k$ elements. Conversely, a perfect matching or an exact cover partitions the universe into triples and hence consists of exactly $k$ disjoint input triples. Thus the input triples themselves form the required {\sc 3-Set Packing} instance.
\end{proof}

\subsection{Open questions}
For fixed maximum set size $d$, our sparsifier retains $\Oh_d(ks^{d-1})$ candidates in each output family. Both the exponent of $s$ and the hidden constant depend on $d$.

\newtcolorbox{packingopenquestion}[1]{after eth outline,colframe=AfterETHOpenLine,title={Open Problem: #1}}

\begin{packingopenquestion}{When the maximum set size grows}
Under \quantSAT, does {\sc Set Packing} admit a $2^{o(k)}|I|^{\Oh(1)}$-time algorithm when every input set has size at most $\lceil\log_2(k+1)\rceil$?
\end{packingopenquestion}

For binary rational weights, Corollary~\resultref{cor:weighted-structural} already guarantees that some output family contains an exact optimum. The algorithm in Section~\ref{sec:weighted} rounds the weights, so two packings of different weights can have the same rounded value.

\begin{packingopenquestion}{Exact optimization with binary weights}
Fix $d\ge3$. Suppose every input set has size at most $d$ and has a nonnegative binary rational weight. Under \quantSAT, can we compute the exact maximum weight of a packing of at most $k$ sets in time $2^{o(k)}|I|^{\Oh_d(1)}$?
\end{packingopenquestion}

\bibliographystyle{alpha}
\bibliography{references,packing-references}
\end{document}